\documentclass[twocolumn]{aastex701}
\usepackage{amsmath,capt-of}
\shorttitle{From Dusk till Dawn}
\shortauthors{Woo}
\newcommand{\Ms}{M_{\odot}}
\newcommand{\rate}{M_{\odot}\,\mathrm{yr}^{-1}}
\newcommand{\nh}{n_{\mathrm H}}
\newcommand{\xmol}{x_{\mathrm H_2}}
\begin{document}
\setlength{\emergencystretch}{1.2em}
\raggedbottom
\setcounter{dbltopnumber}{1}

\hypersetup{pdftitle={From Dusk till Dawn: Gas Supply to a Single Supermassive Protostar during Fragmentation in a Fuzzy Dark Matter Core},pdfsubject={Manuscript v17}}
\title{From Dusk till Dawn: Gas Supply to a Single Supermassive Protostar\\during Fragmentation in a Fuzzy Dark Matter Core}
\author[orcid=0009-0000-4728-6868,gname=Tak-Pong,sname=Woo]{Tak-Pong Woo}
\affiliation{Institute of Astrophysics, National Taiwan University, Taipei 10617, Taiwan}
\affiliation{Department of Physics, National Taiwan University, Taipei 10617, Taiwan}
\email[show]{bonwood@phys.ntu.edu.tw}

\begin{abstract}
We calculate the gas reserve needed to sustain accretion onto a single protostar at $0.10\,\rate$ for 1.65 Myr as its parent cloud fragments. For a prescribed supply and lossless storage, the cumulative mass captured must cover the mass accreted at every stage. If excess gas can be diverted, the largest deficit over any interval of accretion sets the minimum storage capacity. We apply these conditions to $9\times10^5\,\Ms$ of gas entering a trial fuzzy dark matter core at 64 pc over 3 Myr. The adopted particle mass lies below recent Lyman-$\alpha$ limits for pure fuzzy dark matter. We prescribe a transit time of 1 Myr from 8.21 to 0.1 pc. During slow contraction, about 29\% of the gas bypasses fragments. For full capture, no return from fragments and accretion starting 1.35 Myr after the first direct arrival, the required reserve falls from about $2.1\times10^4\,\Ms$ for constant inflow to $9.2\times10^3\,\Ms$ for a shell with a rising mass flux. If other stars consume 0.1\% of the gas per free-fall time in a uniform $10^4\,\Ms$ reservoir of radius 0.1 pc, the reservoir must capture nearly all the shell gas that bypasses fragments. In one case close to this capture threshold, the allowed starting times span only a few thousand years. The actual capture fraction and transport to the stellar surface remain uncertain.
\end{abstract}


\section{Introduction}\label{sec:intro}

A protostar needs $165{,}000\,\Ms$ to accrete at $0.10\,\rate$ for 1.65 Myr. Suppose that about $261{,}000\,\Ms$ reaches the nucleus over 3 Myr and that all of it can be captured. Whether the star can keep accreting depends on when the gas arrives, how much the nucleus can store, and how quickly other stars consume the reserve. During a lull, even a large surplus earlier in the flow helps only to the extent that some gas remains within reach of the star.

Fuzzy dark matter can form a dense core, or soliton, in a galactic nucleus. \citet{woo} proposed that a soliton can bind gas during a little red dot phase. In the calculations of \citet[][Figure~2]{chiu}, a soliton raised the gas density around an existing black hole. The outer inflow slowed near the core radius before the black hole accelerated the gas farther in. Before a black hole forms, the soliton can draw gas inward, but it has no surface on which baryons can accumulate by accretion.

The velocity field at entry depends in part on where the gas encounters a shock. In a primordial halo, \citet[][Section~5.2 and Figure~12]{greif08} found little vorticity at the virial shock. Large velocity gradients developed closer to the center where cold streams met. Gravitational torques in a fluctuating dark core can also spin up the gas \citep[][Section~5.3 and Figure~7]{tocher}. We resolve the incident velocities into components normal and tangential to the shock to determine how much of the dispersion survives the crossing.

\citet[][v3, Equations~III.9 and III.30]{bak} estimated seed masses and inflow rates at the initial baryonic core. Relating a rate at that boundary to the growth of one star requires a model for the gas inside the core.

Fragments in primordial disks can disperse or migrate inward \citep[][Section~3.2, Figures~4--5]{vorobyov}. Some secondary protostars merge with the primary \citep[][Figure~10]{greif}. The mass flux at the inner edge of a simulated disk can also vary in bursts. \citet[][Section~2.1 and Figure~4]{sakurai} assigned about 95\% of the gas crossing the 110 au inner boundary to the star. We count only gas available to the chosen protostar and track the mass locked in neighboring stars separately.

We follow the gas from an inlet at 64 pc to an inner boundary at 0.1 pc. At the inlet we calculate a shell flux and the velocity response to a shock. Within the core we estimate how long a cooling cloud can fragment and how much gas the fragments intercept. For any specified history at the inner surface, Equation~(\ref{eq:store}) tests whether a finite, lossless reservoir can sustain a prescribed draw. We then vary the return times of stripped gas, the dark matter profile, and the consumption of stored gas by other stars. Each calculation has its own dynamical assumptions. The flow between the shock and the stellar surface remains unresolved.

\section{Accretion history and gas supply}\label{sec:setup}
\subsection{Prescribed accretion and the time available for subsequent growth}

We assume that a $10\,\Ms$ protostar has formed by the time accretion begins and that the nucleus contains no black hole. We denote the stellar mass by $M_\star$ and its accretion rate by $m_\star$. We prescribe a constant rate over an interval $D$,
\begin{align}
 m_\star&=0.10\,\rate,\qquad D=1.65\,{\rm Myr},\nonumber\\
 m_\star D&=165{,}000\,\Ms .
 \label{eq:target}
\end{align}
At this rate the fit of \citet[][Section~2.2, Figure~4 and Equation~3]{woods} places the onset of collapse at $165{,}000\,\Ms$. A star starting at $10\,\Ms$ reaches that mass in 1.6499 Myr. Rounding the duration to 1.65 Myr gives a final mass of $165{,}010\,\Ms$ if the star loses no mass. A remnant of $10^5\,\Ms$ would retain at least 60.6\% of the star. The fit reproduces the collapse masses of those stellar models to about 3\%.

At the same accretion rate, the primordial model of \citet[][preprint, Sections~2 and 7, Table~2]{nandal} starts at $2\,\Ms$ and reaches relativistic instability near $108{,}000\,\Ms$. They treat the terminal mass as an upper limit because the calculation omits pulsational instabilities. A $10^5\,\Ms$ remnant would require retention of at least 92.6\% at that mass. The sequence of \citet[][Table~I and Appendix~A]{nagele24} starts at $1000\,\Ms$ and becomes unstable at $53{,}250\,\Ms$. Even complete retention would leave a shortfall of $46{,}750\,\Ms$. We use Equation~(\ref{eq:target}) to compare gas supplies. We leave the stellar evolution and the remnant mass undetermined.

We estimate the time available for black hole growth using the lensed little red dot A2744-QSO1 at $z=7.04$. A fit to the velocity field and widths of the narrow H$\alpha$ line gives a central mass of $\log_{10}(M_f/\Ms)=7.7\pm0.3$ \citep[][Figures~1--3 and Methods]{qso}. The growth calculation below assumes a remnant mass independently of the gas supply. The age of the Universe at the redshift of QSO1 is 755.36 Myr for a flat matter-plus-$\Lambda$ cosmology with $H_0=67.4\,{\rm km\,s^{-1}\,Mpc^{-1}}$ and $\Omega_m=0.315$, neglecting radiation. If the black hole accretes ionized hydrogen continuously at the Eddington limit, growth from $M_i=10^5\,\Ms$ to the central estimate of $M_f$ takes
\begin{equation}
 t_{\rm grow}=\frac{\eta}{1-\eta}\frac{\sigma_T c}{4\pi Gm_p}
 \ln\frac{M_f}{M_i}=311.19\,{\rm Myr}
 \label{eq:edd}
\end{equation}
for a radiative efficiency $\eta=0.1$. The latest seed formation time is then 444.17 Myr after the big bang. If the first gas crosses the 64 pc inlet at $z_i=12$, about 76.6 Myr remain for gas transport, any wait before accretion, stellar growth and collapse. For a constant efficiency and a time-averaged Eddington ratio $\bar\lambda$, the growth time increases by a factor $1/\bar\lambda$ relative to Equation~(\ref{eq:edd}) when $\bar\lambda<1$. At $\bar\lambda=0.8$ the seed must form by $z\simeq12.03$ for the central estimate of $M_f$. Taking $\log_{10}(M_f/\Ms)=7.4$, 7.7 and 8.0 leaves $+42.0$, $-1.2$ and $-44.4$ Myr, respectively, from inlet crossing to the latest seed formation time. Only the lower mass in this comparison permits formation after entry. A single luminosity measurement cannot fix $\bar\lambda$.

\subsection{Core profile and inflow boundary}

We place a spherical inlet at a physical radius $r_c=64$ pc. We chose this scale from the 95\% upper bound on the F770W half-light radius of image A of QSO1 \citep[][Section~4.1 and Appendix~E]{iani}. That measurement applies to the light distribution at the time of observation. The size of the dark core at $z_i$ is unknown. We assume that the core already exists then and assign it a mass close to the later dynamical estimate. The trial profile below encloses only $1.87\times10^3\,\Ms$ within 3 pc.

For a particle of mass $m_\chi$, define $m_{22}=m_\chi c^2/(10^{-22}\,{\rm eV})$. We combine the approximate mass scale of \citet[][Equation~1]{woo} with the density profile of \citet[][Equation~3]{schive},
\begin{align}
 M_s&=10^9\,\Ms\, m_{22}^{-2}(160\,{\rm pc}/r_c),\nonumber\\
 \rho_s(r)&=\rho_0[1+0.091(r/r_c)^2]^{-8}.
 \label{eq:profile}
\end{align}
We determine $\rho_0$ by integrating the profile to infinity and requiring a total mass $M_s$. For $m_{22}=7.06$, the integral gives $5.016\times10^7\,\Ms$ and the central density is $16.51\,\Ms\,{\rm pc}^{-3}$. At $r_c$ the spherical force depends only on the enclosed $1.208\times10^7\,\Ms$. This normalization lowers the central density by 27.3\% relative to the original fit ($22.72\,\Ms\,{\rm pc}^{-3}$ in physical units). We extrapolate its shape beyond the quoted fitting range of $3r_c$. The normalized trial profile differs from the isolated ground state of equal mass. We evolve both initial states in Section~\ref{sec:wave}.

For pure fuzzy dark matter, \citet[][Section~4.1, Equation~4.1]{liu} obtain a 95\% Bayesian lower limit $m_{22}>19$ from the Lyman-$\alpha$ forest. Their frequentist analysis gives $m_{22}>11$ at 95\% confidence. Our choice falls below both limits. At fixed $M_s$, raising $m_{22}$ to 20 in Equation~(\ref{eq:profile}) reduces $r_c$ to 7.97 pc. The gas density and transport would have to be recalculated at that radius. We use the 64 pc core as a test of gas transport and make no inference about the particle mass from QSO1.

Following the gas mass definition and column density convention of \citet[][Equation~3 and preceding text]{woo}, we take $M_g=0.16 f_g M_s$ with $f_g=0.10$. The original cloud of $802{,}510\,\Ms$ supplies the background gravitational field of the gas. We count only the new gas in the stellar fuel budget. The reference pulse brings in $900{,}000\,\Ms$ at $S=0.30\,\rate$ over $L=3$ Myr. Since the incoming gas has a mass comparable to that of the cloud, its effect on the background could change the supply.

A stream covering a fraction $f_\Omega$ of the fixed sphere with hydrogen number density $n_{\rm str}$ and inward speed $|v_r|$ carries a mass flux $4\pi r_c^2f_\Omega(1.4m_p n_{\rm str})|v_r|$. For the reference pulse at $10\,{\rm km\,s^{-1}}$, this requires $f_\Omega n_{\rm str}\simeq16.5\,{\rm cm^{-3}}$. The density in the stream may differ from the cloud average. Section~\ref{sec:wave} limits the flux using the speed of the cloud boundary.

If both gas components remain inside projected radius $R$, their mean hydrogen column is $(M_g+SL)/[\pi R^2(1.4m_p)]$. Reaching $10^{24}\,{\rm cm}^{-2}$ requires $R\lesssim6.95$ pc even before star formation or ejection removes any gas. A projected mean alone leaves the column along an individual sightline and the resulting little red dot spectrum undetermined.

\section{Gas inflow at 64 pc}\label{sec:outside}

\subsection{The sonic point of a steady isothermal flow}

We test whether a steady, spherical, isothermal flow can pass smoothly through a sonic point at the prescribed mass flux $S$. We neglect rotation, the host halo, and feedback. We begin with the gravity of the extended dark core alone. Gas at rest at infinity has temperature $T_\infty=8000$ K, specified independently of the initial cloud temperature $T_0$. Let $v>0$ denote the inward speed. For 0.1 helium atoms and $2\times10^{-4}$ free electrons per hydrogen nucleus, the isothermal sound speed satisfies $a_\infty^2=1.1002k_BT_\infty/(1.4m_p)$.

Without gas self-gravity, a smooth sonic crossing at $r_{\rm s}$ requires $GM_s(<r_{\rm s})=2a_\infty^2r_{\rm s}$. The outer root, 2.08 kpc, lies close to the point-mass estimate $GM_s/(2a_\infty^2)$. The trial profile encloses nearly its entire mass at this radius and just 24.1\% at 64 pc. The point-mass approximation thus gives an accurate force for the dark core at the outer root, where the host halo may also contribute to the gravity.

With $\Phi_s(\infty)=0$, the Mach number $\mathcal M=v/a_\infty$ on the supersonic branch obeys
\begin{align}
 \frac{\mathcal M^2-1}{2}-\ln\mathcal M
 &=2\ln\frac{r}{r_{\rm s}}+
 \frac{\Phi_s(r_{\rm s})-\Phi_s(r)}{a_\infty^2}.
 \label{eq:mach}
\end{align}
For a mass flux $S$, continuity fixes the density at the sonic point. The implied hydrogen number density at infinity is $n_{{\rm H},\infty}=0.00484\,{\rm cm}^{-3}$. The travel time from $r_{\rm s}$ to $r_c$ is $\int_{r_c}^{r_{\rm s}}dr/v=151.3$ Myr. Multiplying by $S$ gives a gas mass of $4.54\times10^7\,\Ms$ between these radii, or $0.905M_s$. Gas self-gravity at the sonic point would then be comparable to the gravity of the dark core.

Maintaining a constant temperature also requires a way to remove compressional heat. At the sonic point, the hydrogen density is $0.0217\,{\rm cm}^{-3}$ and the atomic cooling law in Appendix~\ref{app:checks} gives a cooling time of $6.06\times10^4$ Myr, far longer than the local compression time $|2v/r+v^\prime|^{-1}$ of 282 Myr.

With gas self-gravity, a gas density approaching a positive constant at infinity would give an enclosed mass growing as $r^3$. We therefore work locally around the sonic point. Let $M_{\rm enc}$ be the total enclosed mass and $\rho_{\rm ext}$ the density of all matter other than the inflowing gas. In a region free of mass sources and sinks, $\dot M=4\pi r^2\rho v$ is constant. Primes denote radial derivatives. Including a distributed external mass in the spherical flow equations of \citet[][Equations~1--4 and 10--12]{jiao} gives
\begin{align}
 (v-a_\infty^2/v)v'&=\frac{2a_\infty^2}{r}-\frac{GM_{\rm enc}}{r^2},\nonumber\\
 M_{\rm enc}'&=4\pi r^2\rho_{\rm ext}+\dot M/v.
 \label{eq:steady}
\end{align}
At a smooth sonic crossing, $GM_{\rm enc}=2a_\infty^2r_{\rm s}$. Differentiating the momentum equation with respect to radius and evaluating it at the crossing gives
\begin{align}
 2(r_{\rm s}v'_{\rm s})^2
 &=2a_\infty^2-4\pi G r_{\rm s}^2\rho_{\rm ext}(r_{\rm s})
   -G\dot M/a_\infty,\nonumber\\
 \dot M&\le 2a_\infty^3/G .
 \label{eq:sonic}
\end{align}
The bound follows from a real velocity gradient and $\rho_{\rm ext}\ge0$. It holds at any smooth sonic crossing of a steady, spherical, isothermal flow in a source-free region. A flow that remains subsonic, or one that enters and remains supersonic, need never pass through such a point. Time-dependent and nonisothermal flows require separate tests.

For $a_\infty=7.20$ km s$^{-1}$ the upper bound is $0.1778\,\rate$. At 4000 K it falls to $0.0629\,\rate$. A smooth crossing at $S$ requires $a_\infty\ge8.58$ km s$^{-1}$. A nonzero steady flux also requires an inner sink, since $4\pi r^2\rho v$ vanishes at a regular center with finite density and speed.

The classical point-mass solution neglects gas self-gravity and takes the gas to be at rest at infinity \citep[][Equation~10]{bondi}. At fixed accretor mass, ambient density, composition, and isothermal solution branch, its accretion rate scales as $a_\infty^{-3}$. Lowering the temperature raises that rate and lowers the local bound in Equation~(\ref{eq:sonic}).

\subsection{Infall of a bound gas shell}\label{sec:shell}

A finite shell can cross $r_c$ at a rate above the bound in Equation~(\ref{eq:sonic}). We release a uniform shell from rest between 192 and 253.45 pc, neglecting pressure and angular momentum. We set the inner radius to $3r_c$ and choose the outer radius so that the last layer arrives 3 Myr after the first. The shell has mass $M_{\rm sh}=SL$ and hydrogen density $\nh=0.675\,{\rm cm}^{-3}$. The gas starts out bound. Permanent capture of an initially unbound stream in a static potential would require the gas to lose or transfer energy.

For a layer initially at $R_i$, let $m$ denote the shell mass initially interior to that layer. If all interior gas remains inside the layer, its speed and arrival time are
\begin{align}
 v^2(r)&=2[\Phi_s(R_i)-\Phi_s(r)]\nonumber\\
 &\quad+2G(M_g+m)(1/r-1/R_i),\nonumber\\
 t_{\rm in}(m)&=\int_{r_c}^{R_i}\frac{dr}{v(r)} .
 \label{eq:shell}
\end{align}
Successive layers arrive in order from 5.96 to 8.96 Myr after release. At any radius traversed by two layers, the outer one moves faster. The time between their passages decreases inward and remains positive even at its minimum at $r_c$. The inflow rate $S_{\rm sh}=(dt_{\rm in}/dm)^{-1}$ rises from 0.240 to $0.361\,\rate$. We measure time within the pulse from the first crossing of $r_c$.

\subsection{Velocity fluctuations across the accretion shock}\label{sec:shock}

The shell reaches $r_c$ at 51--57 km s$^{-1}$ with $\nh=2.60$--$3.50\,{\rm cm^{-3}}$. The trial dark core alone gives a local escape speed of 68.9 km s$^{-1}$. The core has no material surface at $r_c$. We model the local collision as the shell overtakes the edge of the cloud in Section~\ref{sec:thermal}, initially contracting at 8.83 km s$^{-1}$.

At first contact we solve for two moving shocks with equal pressure and normal velocity across the contact discontinuity. In the core frame, a shell incident at $U=54$ km s$^{-1}$ with $\nh=3.05\,{\rm cm^{-3}}$ gives an inward contact speed of 19.34 km s$^{-1}$. The shock in the shell moves inward at $v_{\rm sh}=5.99$ km s$^{-1}$. The pressure at the contact is 4.78 times the initial cloud pressure.

At that instant the mass flux per unit area through the shock is $\rho_{\rm sh}(U-v_{\rm sh})$, where $\rho_{\rm sh}$ is the upstream shell density. Its ratio to the flux $\rho_{\rm sh}U$ through a fixed surface is 0.889. Each local calculation starts from the same cloud state. Integrating the flux over the 3 Myr pulse would require the subsequent motion and area of the shock and the evolving upstream density and velocity.

We treat neighboring patches independently until pressure waves can travel between them. With both upstream densities and temperatures fixed and the cloud smooth, a 1 km s$^{-1}$ increase in shell speed raises the downstream normal speed by 0.31 km s$^{-1}$ to first order. The two tangential components pass through unchanged. Weak isotropic fluctuations in the shell retain $(2+0.31^2)/3\simeq0.70$ of their specific kinetic energy (Appendix~\ref{app:shock}). A normal velocity fluctuation common to both streams survives in full.

An oblique shock deflects the mean flow. Figure~\ref{fig:shock}a separates the dispersion within groups of like orientation from differences between group means. At a spherical shock centered on the star, the velocity jump is radial. Each parcel therefore conserves its specific angular momentum $\mathbf j$ about the star across the shock, since $\Delta\mathbf j=\mathbf r\times\Delta\mathbf v=0$. A spherical gravitational field also exerts zero torque even if it varies with time.

Consider one parcel in the zero-tilt example of Figure~\ref{fig:shock}a. We impose the perturbations at $r_c$ after the radial infall calculation. Each tangential component has magnitude $v_t=2$ km s$^{-1}$, giving $j_i=\sqrt{2}r_cv_t=181.0\,{\rm pc\,km\,s^{-1}}$. Suppose the parcel has negative mechanical energy at $r_a=0.1$ pc. We hold the trial dark core fixed and omit the host halo. Among spherical baryon distributions, placing the entire cloud, pulse, and initial star at the center maximizes the escape speed there. This gives $M_b=M_g+SL+10\,\Ms\simeq1.703\times10^6\,\Ms$. Using the central depth $|\Phi_s(0)|=4\pi G\rho_0r_c^2/[14(0.091)]$ as an upper bound on $|\Phi_s(r_a)|$, we obtain
\begin{align*}
 j&\le r_a\sqrt{2\bigl[|\Phi_s(0)|+GM_b/r_a\bigr]}\\
 &\simeq39.01\,{\rm pc\,km\,s^{-1}} .
\end{align*}
The parcel must transfer at least 78.4\% of its initial specific angular momentum to meet this bound. Mixing of counterrotating streams or a nonspherical gravitational field could transfer angular momentum. This single parcel gives no estimate of the mass fraction captured.

At $U=54$ km s$^{-1}$ the ideal gas jump gives a shell temperature of $7.36\times10^4$ K. Ionization can then change the electron abundance rapidly \citep[][Figures~1 and 3]{susa}. Cooling in the compressed layer depends on how long the gas stays there. We do not follow the postshock chemistry or determine the residence time. Section~\ref{sec:thermal} starts from a prescribed cloud state, and Section~\ref{sec:time} tests how a delay changes the supply to the star.

\section{Cloud cooling and fragmentation inside the core}\label{sec:thermal}

We estimate the fraction $p$ of incoming gas that escapes interception by fragments. We assign each parcel the density, gravity, and temperature history of a uniform reference cloud contracting in the fixed trial potential. The clock for each parcel starts at its own crossing of 64 pc. Only new arrivals count toward the stellar supply. We hold the reference cloud fixed against changes in the mass of the direct stream. The resulting histories describe individual parcels and omit the mutual gravity and collisions of successive arrivals.

\subsection{Temperature during homologous contraction}

\begin{figure*}[!tp]\centering
\includegraphics[width=0.965\textwidth,height=.67\textheight,keepaspectratio]{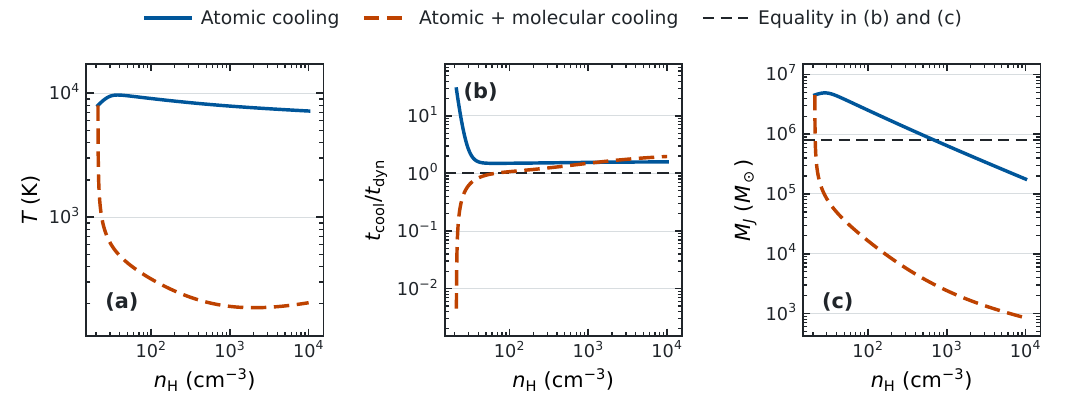}
\caption{Reference cloud with and without molecular cooling. Both runs use the same prescribed density history. Panels (a)--(c) give the temperature, the ratio of radiative cooling time to dynamical time, and the thermal Jeans mass. Horizontal lines mark $t_{\rm cool}=t_{\rm dyn}$ and $M_J=M_g$. With molecules, rapid cooling begins before the cloud first exceeds its Jeans mass.}\label{fig:thermal}\end{figure*}

The reference cloud starts at $R=r_c$ and $T_0=8000$ K. For a uniform sphere with $\rho_g=1.4m_p\nh$, the hydrogen density $\nh=3M_g/(4\pi R^3\,1.4m_p)$ starts at $n_0=21.1\,{\rm cm}^{-3}$. We prescribe homologous contraction in the density variable $y=\ln(\nh/n_0)$,
\begin{align}
 R&=r_c e^{-y/3},\qquad M(R)=M_g+M_s(<R),\nonumber\\
 \frac{dt}{dy}&=t_{\rm comp}=\pi\sqrt{\frac{R^3}{8GM(R)}}.
 \label{eq:traj}
\end{align}
The local density e-folding time equals the free-fall time of a uniform sphere at the mean enclosed density. The cloud edge initially moves inward at $R/(3t_{\rm comp})=8.83\,{\rm km\,s^{-1}}$. At $t_{\rm pass}=8.62$ Myr, the density reaches $10^4\,{\rm cm}^{-3}$ and $R=8.21$ pc. The fixed trial profile encloses only $3.80\times10^4\,\Ms$ of dark matter there. Gas now dominates the enclosed mass. We stop the contraction calculation at this density and treat transport to the inner aperture separately.

The gas contains no dust or metals. We fix the electron fraction at $x_e=2\times10^{-4}$ and the molecular abundance $\xmol=n_{\rm H_2}/\nh$ at either zero or $10^{-3}$, with all abundances measured per hydrogen nucleus. Neutral helium adds $0.1\nh$ to the particle density $n_p=(1.1+x_e-\xmol)\nh$. The isothermal sound speed satisfies $c_s^2=n_pk_BT/\rho_g$. We take the specific thermal energy to be $3c_s^2/2$ and evolve it according to
\begin{equation}
 \frac{3}{2}\frac{dc_s^2}{dy}
 =c_s^2-\frac{t_{\rm comp}\mathcal L}{\rho_g}.
 \label{eq:cool}
\end{equation}
The radiative power per unit volume $\mathcal L$ includes line emission from H\,\textsc{i} excited by electrons and from H$_2$ excited by collisions with H\,\textsc{i}. The density of neutral H atoms is $(1-x_e-2\xmol)\nh$. For each molecule we add the inverse cooling rates in the low-density and local thermodynamic equilibrium limits and invert the sum (Appendix~\ref{app:checks}). We assume that the photons escape. The total hydrogen column alone does not determine the optical depths of the lines. We specify the abundances independently of the shock and omit the reactions and radiation field that would determine them.

\citet[][Figure~2]{woo} obtained short cooling times for $m_{22}=2$ over a range of virial temperatures set by the potential. The rates also depend on density and composition. Here we specify $T_0$ independently and include gas in the enclosed mass when evaluating the dynamical time in their Equation~(11). Along the prescribed trajectory,
\begin{align*}
 t_{\rm dyn}&=\sqrt{R^3/[GM(R)]}=\frac{\sqrt{8}}{\pi}t_{\rm comp},\\
 t_{\rm cool}&=\frac{3\rho_g c_s^2}{2\mathcal L},\qquad
 \frac{d\ln T}{dt}=\frac{2}{3t_{\rm comp}}-\frac{1}{t_{\rm cool}} .
\end{align*}
At entry, $t_{\rm dyn}=2.13$ Myr. For the adopted electron fraction, the initial radiative cooling time is $9.56\times10^3$ yr with molecules and 62.2 Myr with atomic cooling alone. On the molecular track, $t_{\rm cool}=t_{\rm dyn}$ at 2.46 Myr, when $\nh\simeq65\,{\rm cm^{-3}}$. The temperature continues to fall until $t_{\rm cool}=3t_{\rm comp}/2$ at 7.61 Myr.

We define rapid cooling by $t_{\rm cool}<t_{\rm dyn}$. A falling temperature requires only $t_{\rm cool}<3t_{\rm comp}/2\simeq1.666t_{\rm dyn}$ under the adopted compression law. At 5 Myr, for instance, $t_{\rm cool}/t_{\rm dyn}=1.21$ and the molecular gas is still cooling. In a general contracting flow, the compression time $(d\ln\rho_g/dt)^{-1}$ need not remain in a fixed ratio to $t_{\rm dyn}$.

\subsection{Time above the Jeans threshold}

We use the local gas density alone in the isothermal Jeans mass and gas free-fall time. Dark matter still affects the contraction rate. We integrate over the time above the Jeans threshold in units of the local gas free-fall time,
\begin{align}
 M_J&=\frac{\pi^{5/2}c_s^3}{6G^{3/2}\rho_g^{1/2}},
 \qquad t_{\rm ff,g}=\sqrt{\frac{3\pi}{32G\rho_g}},\nonumber\\
 I_J&=\int_0^{t_{\rm pass}}\mathbf{1}_{M_g>M_J}\frac{dt}{t_{\rm ff,g}}.
 \label{eq:exposure}
\end{align}
Both clouds take the same time to contract because their density histories are prescribed. With atomic cooling alone the cloud ends at 7200 K with $M_J=1.77\times10^5\,\Ms$. Molecular cooling lowers these values to 204 K and $846\,\Ms$ (Figure~\ref{fig:thermal}). The cloud first exceeds its Jeans mass at 6.44 Myr with atomic cooling and at 0.027 Myr with molecules. By the earlier crossing, the density has risen by just 1.2\% and the temperature has fallen to about 2540 K. Rapid cooling thus lowers the Jeans mass before appreciable compression. The crossing alone gives no evidence that a fragment has formed.

We count a parcel as intercepted when a fragment first removes it from the direct stream. For $M_g>M_J$, we prescribe a constant fractional removal rate $\epsilon_{\rm lock}$ per gas free-fall time. This coefficient requires independent calibration. The surviving fraction obeys $dp=-\epsilon_{\rm lock}p\,dI_J$ with $p(0)=1$, giving
\begin{equation}
 p=\exp(-\epsilon_{\rm lock}I_J).
 \label{eq:massflow}
\end{equation}
The prescribed contraction gives 2.432 gas free-fall times above threshold for atomic gas and 4.122 for molecular gas. At $\epsilon_{\rm lock}=0.30$, the corresponding direct fractions are $p=0.482$ and 0.290. With full capture and a common transit time, an inflow of $0.30\,\rate$ supplies $0.145$ and $0.0871\,\rate$ directly. The direct fraction on the molecular track defines $p_{\rm ref}$. Meeting the target on this track at the adopted efficiency requires returned or stored gas. For $\epsilon_{\rm lock}\le\ln(3)/I_J\simeq0.26654$, direct feeding alone suffices without storage.

The molecular value nearly saturates a bound set by the density history. Dropping the indicator in Equation~(\ref{eq:exposure}) gives $I_J\le\int\sqrt{M_g/M(R)}\,dy=4.12458$. For the reference pulse, we locate the crossing by interpolating $\ln(M_g/M_J)$ at 1760 equally spaced samples in $y$. Solving for the root directly shifts $p$ from 0.290398 to 0.290396. We use the same unrounded reference value in each comparison.

The upper integration limit affects the fraction that remains. If interception ends when $\nh$ first reaches $10^3$, $3\times10^3$, or $10^4\,{\rm cm}^{-3}$, the molecular track gives $p=0.5493$, 0.4104, or 0.2904, respectively. These values carry over to the inner aperture only if no further gas leaves the direct stream. The model supplies no physical criterion for interception to cease at 8.21 pc.

The threshold $M_g>M_J$ refers to the entire cloud. On the molecular track $M_J$ decreases monotonically. A perturbation of mass $M_J(t_b)$ therefore spends no time above its own Jeans threshold before $t_b$. The dense fragments considered below require preexisting structure or collapse on a larger scale. Their abundance cannot be inferred from $I_J$.

\subsection{Direct supply at lower initial temperatures}

At fixed composition and density history, varying $T_0$ changes only the initial condition of the scalar equation $\dot T=F(t,T)$ (Table~\ref{tab:cold}). Uniqueness at positive temperature prevents a cooler solution from crossing a warmer one. Since $M_J\propto T^{3/2}$ at fixed density, lowering $T_0$ cannot reduce $I_J$ or raise the direct fraction. This ordering may fail if pressure alters the contraction.

\par\medskip\noindent\begin{minipage}{\columnwidth}\centering
\captionof{table}{Cooling and direct supply at different initial temperatures}\label{tab:cold}
{\footnotesize\setlength{\tabcolsep}{1.2pt}\renewcommand{\arraystretch}{1.12}
\begin{tabular*}{.997\linewidth}{@{\extracolsep{\fill}}rrrrr@{}}\hline\hline
$T_0$ (K) & \multicolumn{2}{c}{$\min(t_{\rm cool}/t_{\rm dyn})$} & \multicolumn{2}{c}{$pS$ ($\rate$)}\\ & Atomic & With H$_2$ & Atomic & With H$_2$\\ \hline
8000 & 1.4959 & 0.0045 & 0.14461 & 0.08712\\
6000 & 1.5017 & 0.0056 & 0.14461 & 0.08711\\
4000 & 1.5116 & 0.0106 & 0.14461 & 0.08709\\
2000 & 1.5327 & 0.0519 & 0.13622 & 0.08704\\
1000 & 1.5552 & 0.2803 & 0.10077 & 0.08704\\
500 & 1.5726 & 1.0988 & 0.08704 & 0.08704\\
\hline\end{tabular*}}\par\smallskip
{\footnotesize\raggedright\emph{Note.} Each pair follows the same density history at fixed composition. The last two columns give the rate at which gas bypasses fragments for an inlet flux $S=0.30\,\rate$.\par}\end{minipage}\par\medskip

Cooling can be slower at lower initial temperature. At 6000 K the initial atomic cooling time rises to about 6270 Myr because the excitation rate falls exponentially as the gas cools, even at fixed electron fraction. Below about 2530 K both clouds satisfy $M_g>M_J$ at entry. Compression can temporarily raise $M_J$ above $M_g$ again in the atomic case, so we sum over all intervals above threshold. At 500 K the molecular track has $t_{\rm cool}>t_{\rm dyn}$ throughout, yet the gas cools to 186 K before reheating. The low initial temperatures test sensitivity to this input. We have not modeled how an atomic cloud would cool to these temperatures.

\subsection{Contraction under pressure and gravity}\label{sec:vir}

To calculate the acceleration of the cloud edge, we apply the scalar virial equation to a uniform sphere of fixed mass in homologous motion. For $I=3M_gR^2/5$, the bulk kinetic term cancels the term in $\ddot I/2$ proportional to $\dot R^2$. Neglecting surface pressure leaves the contributions from thermal support, gas self-gravity, and the dark core,
\begin{equation}
 \ddot R_{\rm vir}=\frac{5c_s^2}{R}-\frac{GM_g}{R^2}
 -\frac{5G}{R^4}\int_0^R M_s(<r)\,r\,dr .
 \label{eq:virialclosure}
\end{equation}
The thermal term uses the volume-averaged pressure. A uniform external pressure $P_{\rm ext}$ over the whole sphere would add $-5P_{\rm ext}/(\rho_gR)$ to Equation~(\ref{eq:virialclosure}). The shock calculation in Section~\ref{sec:shock} gives the pressure at first contact and leaves its duration and surface coverage unknown. We set $P_{\rm ext}=0$ in all these integrations. The single radius cannot resolve internal shocks or pressure gradients.

At 8000 K the ratio of thermal support to the total inward gravitational acceleration is 0.269 for the molecular cloud. The ratio rises to 4.81 without the dark force. The core thus reverses the initial acceleration from outward to inward.

\begin{figure*}[!tp]\centering
\includegraphics[width=0.965\textwidth,height=.67\textheight,keepaspectratio]{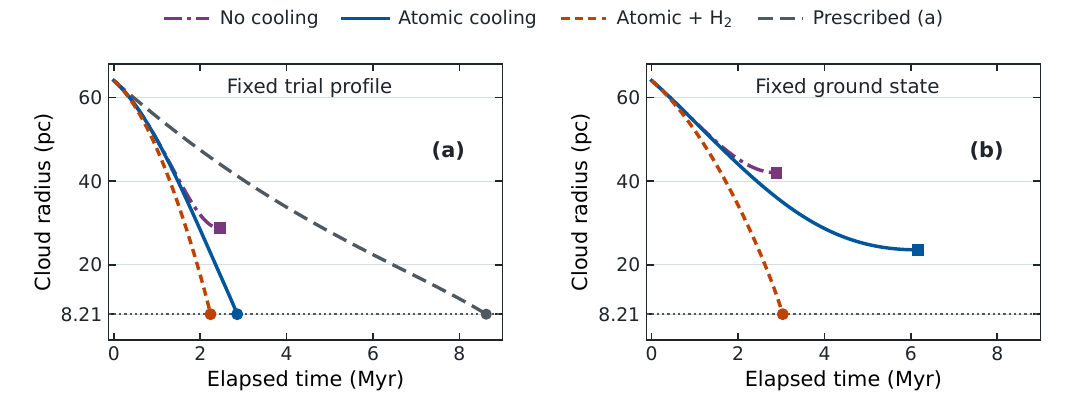}
\caption{First contraction from 64 pc at a common initial inward speed in two fixed dark potentials. Panel (a) uses the trial profile and panel (b) the isolated ground state. Circles mark arrival at 8.21 pc and squares the first minimum in radius. Each integration ends at the first of these events. The gray curve in (a) gives the prescribed contraction for both cooling laws. The nonradiative control retains the atomic composition.}\label{fig:virial}\end{figure*}

We integrate Equation~(\ref{eq:virialclosure}) together with the temperature equation
\begin{equation}
 \frac{d\ln T}{dt}=-2\frac{\dot R}{R}-\frac{1}{t_{\rm cool}} .
 \label{eq:virtemp}
\end{equation}
We retain $t_{\rm dyn}=\sqrt{R^3/[GM(R)]}$. The solution now sets the compression time $t_{\rm comp}=R/(3|\dot R|)$ during contraction. The three runs in Figure~\ref{fig:virial}a start at $\dot R=-8.83$ km s$^{-1}$ and end when the density reaches $10^4\,{\rm cm}^{-3}$ or the cloud first rebounds. Without radiative losses, $TR^2$ remains constant and the cloud rebounds at 28.76 pc. This control holds the heat capacity fixed even at high temperatures.

With atomic cooling, the initial temperature rise drives a steep increase in the excitation rate. At 0.815 Myr, $t_{\rm cool}$ drops below $t_{\rm dyn}$. The cloud reaches 8.21 pc at 2.856 Myr with a temperature of 7919 K. With molecules, it reaches the same radius at 2.239 Myr and 396 K. Starting from rest lengthens the respective transit times to 3.639 and 2.773 Myr. The dark potential remains fixed in all runs.

Faster contraction shortens the time available for interception. For the adopted initial speed, $I_J$ falls to 0.517 for atomic gas and 0.745 for molecular gas. If every parcel in a given model follows the same trajectory, the rates $pS$ that escape interception are 0.257 and $0.240\,\rate$, respectively. At the same $\epsilon_{\rm lock}=0.30$, the direct fraction on the molecular track rises from 0.290 to 0.800.

At full capture the molecular rate is 2.4 times the stellar demand. When the integration ends, the cloud edge still moves inward at 42.17 km s$^{-1}$ and the gas is heating again. The cooling time is $0.287t_{\rm dyn}$. Heating resumes because $t_{\rm cool}=0.110$ Myr exceeds $1.5t_{\rm comp}=0.0952$ Myr. Dissipation of the remaining bulk kinetic energy could heat the gas further. The calculation ends before the gas settles.

At the same inlet radius and initial speed, we repeat the calculation in the fixed potential of the isolated ground state from Section~\ref{sec:wave}. The dark mass inside 64 pc is now $4.94\times10^6\,\Ms$. The nonradiative cloud rebounds at 41.99 pc. With atomic cooling, $t_{\rm cool}<t_{\rm dyn}$ from 1.039 to 3.603 Myr, but the first contraction ends at 23.58 pc (Figure~\ref{fig:virial}b). This interval of rapid cooling does not suffice to bring the cloud to 8.21 pc. The molecular cloud reaches that radius at 3.035 Myr with an inward speed of 33.53 km s$^{-1}$ and $pS=0.221\,\rate$. We do not follow subsequent oscillations.

\subsection{Work and pressure support along the prescribed trajectory}

For the remaining tests we adopt the slower contraction in Equation~(\ref{eq:traj}), which allows more time for interception by fragments. Sustaining this motion requires an additional force. The prescribed trajectory gives $\dot R^2=8GM/(9\pi^2 R)$ and $\ddot R_{\rm imp}=4G(dM/d\ln R-M)/(9\pi^2 R^2)$. On the molecular track the required outward acceleration $\Delta a=\ddot R_{\rm imp}-\ddot R_{\rm vir}$, in units of $GM/R^2$, starts at 0.865, exceeds unity during cooling, and ends at 0.946. The model leaves the source of this force unspecified.

A force proportional to radius does work $(3/5)\Delta a\,dR$ per unit mass. With $q=R\Delta a/5$ and energies per unit mass in $({\rm km\,s^{-1}})^2$, the force removes $\int q\,dy=529.37$ and radiation removes 87.84. Radiation accounts for 14.2\% of the energy loss. The specific energy includes bulk kinetic energy $3\dot R^2/10$, thermal energy $3c_s^2/2$, gas self-gravity $-3GM_g/(5R)$, and the mass-weighted mean of $\Phi_s$. In the freely accelerating molecular cloud, radiation alone removes 93.72 in the same units. Most of the energy difference between the two trajectories remains in bulk motion.

To return all the extracted work to the gas as heat, we add $q$ to the right side of Equation~(\ref{eq:cool}) and recalculate the force at the updated temperature. The final temperature rises to 598 K and the minimum Jeans mass to $4243\,\Ms$. Nearly the entire trajectory still contributes to $I_J$, so the estimated direct rate changes by less than $10^{-5}\,\rate$.

\begin{figure*}[!tp]\centering
\includegraphics[width=0.965\textwidth,height=.67\textheight,keepaspectratio]{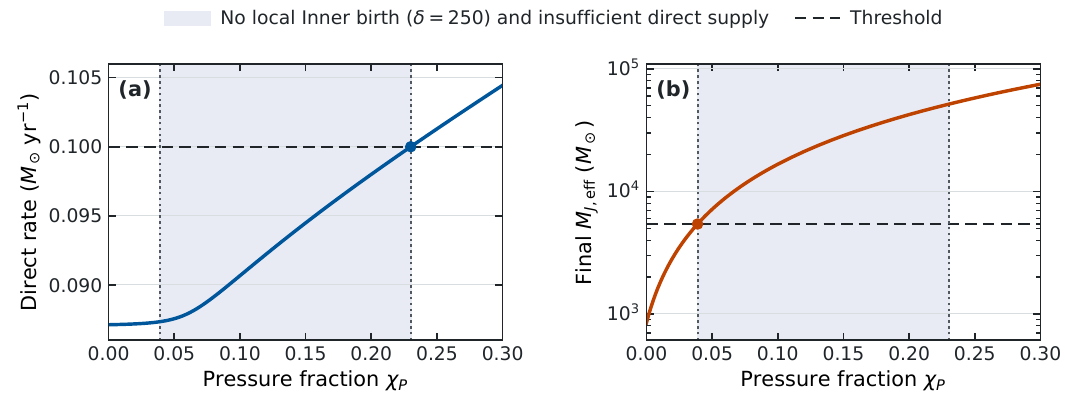}
\caption{Response to pressure support on the scale of a perturbation at fixed molecular temperature history. Panel (a) gives the direct rate at full capture and panel (b) the final effective Jeans mass. Horizontal lines mark the target rate and the maximum mass allowed by the size limit for the Inner orbit at a density contrast of 250 (Section~\ref{sec:fates}). In the shaded interval the direct rate falls short of the target and even the smallest fragment exceeds the size limit.}\label{fig:support}\end{figure*}

In a separate test we retain the original temperature history and let a fraction $\chi_P$ of $\Delta a$ act on perturbations as isotropic pressure. With the same virial coefficient, the corresponding velocity dispersion and Jeans mass satisfy
\begin{equation}
 \sigma_{\rm eff}^2=\chi_P q,\qquad
 M_{J,{\rm eff}}=M_J(1+\chi_P q/c_s^2)^{3/2}.
 \label{eq:effective}
\end{equation}
At $\chi_P=0.05$, the minimum mass rises to $7145\,\Ms$ and the direct rate is $0.08756\,\rate$. The rate reaches the target near $\chi_P=0.230$ for the prescribed compression and temperature histories (Figure~\ref{fig:support}). Our reference choice $\chi_P=0$ requires the force that slows the cloud to provide negligible support on the perturbation scale. The source of this force and the energy supply for any random motions it drives remain unspecified.

\section{Continuous gas supply to a single star}\label{sec:time}
\subsection{Transit times and capture}

Time $t$ runs from the first entry of gas at 64 pc. The direct stream first reaches 0.1 pc at $t_a$, and the star can begin accreting as early as $t_r$. We begin accumulating gas at $u=t-t_a=0$. Accretion begins at $u=s\ge\max(0,t_r-t_a)$. We neglect stellar evolution during the wait. If a black hole of mass $M_i$ forms a time $\tau_{\rm BH}$ after accretion ends, the example in Equation~(\ref{eq:edd}) requires $t_a+s+D+\tau_{\rm BH}\lesssim76.6$ Myr.

For a common transit time $t_p=t_{\rm pass}+\tau_{\rm inner}$ we initially set $t_a=t_r=t_p$. For direct gas the transit comprises the time $t_{\rm pass}$ from Equation~(\ref{eq:traj}) and a further $\tau_{\rm inner}=1$ Myr to reach the inner boundary. A fraction $p$ of the inflow arrives directly. Of the intercepted mass, a fraction $f$ returns as gas after a nonnegative additional delay. We call gas captured if it is available for immediate withdrawal or storage on behalf of the chosen star. We prescribe this fraction at 0.1 pc and do not integrate the flow to the stellar surface. Both streams have the same capture fraction $\zeta$, with $\zeta=1$ unless otherwise specified.

Assume an exponential delay distribution of mean $\tau$ and denote the gas awaiting return after its nominal direct arrival time by $J$. For a pulse with $S_L(u)=S$ at $0\le u<L$ and zero otherwise, the return mass in transit and the cumulative captured mass $A$ obey
\begin{align}
 \dot J &= f(1-p)S_L-J/\tau,\nonumber\\
 \dot A &=\zeta(pS_L+J/\tau),\qquad J(0)=A(0)=0 .
 \label{eq:transit}
\end{align}
The total captured mass before diversion or leakage is $\zeta[p+f(1-p)]SL$. Material in $J$ becomes available only on arrival. For the integration we express all mass rates in $\Ms\,{\rm Myr}^{-1}$.

\subsection{Minimum reservoir capacity}

Let $A$ include captured gas before diversion and let $B$ count only gas still in reserve. We prescribe $A$ independently of $B$ and allow immediate withdrawal. The reservoir starts empty, $B(0)=0$, and can store any mass up to $C$. Surplus gas may be diverted permanently at any time. With no losses from storage, accretion at $m_\star$ for a duration $D$ beginning at $s$ is possible if and only if
\begin{align}
 A(u)&\ge m_\star(u-s) \quad(s\le u\le s+D),\nonumber\\
 C&\ge\max_{s\le v\le u\le s+D}
 \left[m_\star(u-v)-A(u)+A(v)\right].
 \label{eq:store}
\end{align}
The first inequality limits cumulative accretion to the mass captured since the reservoir was empty at the outset. The second requires enough capacity to cover the largest deficit over any subinterval of accretion, with zero deficit at $u=v$.

Retaining all gas up to overflow proves sufficiency. A shortage before the first overflow would violate the first inequality. After overflow the second inequality rules out a shortage measured from the last time the reservoir was full. Necessity follows from mass conservation, since even a full reservoir at $v$ cannot cover a deficit larger than its capacity. This argument assumes that we can divert any surplus.\footnote{The sequent peak algorithm for reservoir sizing uses a related running deficit \citep[cf.][Equation~1]{vogel}. Here the initial stock is zero and the demand lasts for a single finite interval.} If all gas arriving before accretion must be retained, the lossless case also requires $C\ge A(s)$.

For a leakage rate $B/t_{\rm loss}$, write $\lambda=1/t_{\rm loss}$ and set $h_s(w)=1$ during accretion and zero otherwise. Applying an integrating factor to the mass balance gives the exact conditions
\begin{align}
 X(u)&=\int_0^u e^{\lambda w}[\dot A(w)-m_\star h_s(w)]\,dw,\nonumber\\
 X(u)&\ge0,\qquad 0\le u\le s+D,\nonumber\\
 C&\ge\max_{0\le v\le u\le s+D}
 e^{-\lambda v}[X(v)-X(u)] .
 \label{eq:leak}
\end{align}
At overflow the transformed mass is $e^{\lambda v}C$. Applying the deficit argument from that time gives the third line, with the filling phase now included in the maximization. For $\lambda=0$, $X$ is nondecreasing before accretion begins, and the conditions reduce to Equation~(\ref{eq:store}). When the reservoir changes the incoming orbits or loses gas at a nonlinear rate, the corresponding mass evolution must be solved separately.

\subsection{Supply histories at fixed total mass}

Along the molecular reference path, $p_{\rm ref}\simeq0.2903979363$. A constant inlet supplies gas directly at $0.08712\,\rate$ for 3 Myr, below the required rate throughout. The direct mass totals $261{,}358\,\Ms$, exceeding the target by $96{,}358\,\Ms$. With full capture and no return, completing accretion within the pulse requires an initial reserve of $(m_\star-p_{\rm ref}S)D\simeq21{,}253\,\Ms$, which takes 0.244 Myr to accumulate. At the same direct rate a full $10^4\,\Ms$ reservoir covers the deficit for only 0.776 Myr.

\begin{figure*}[!tp]\centering
\includegraphics[width=0.965\textwidth,height=.67\textheight,keepaspectratio]{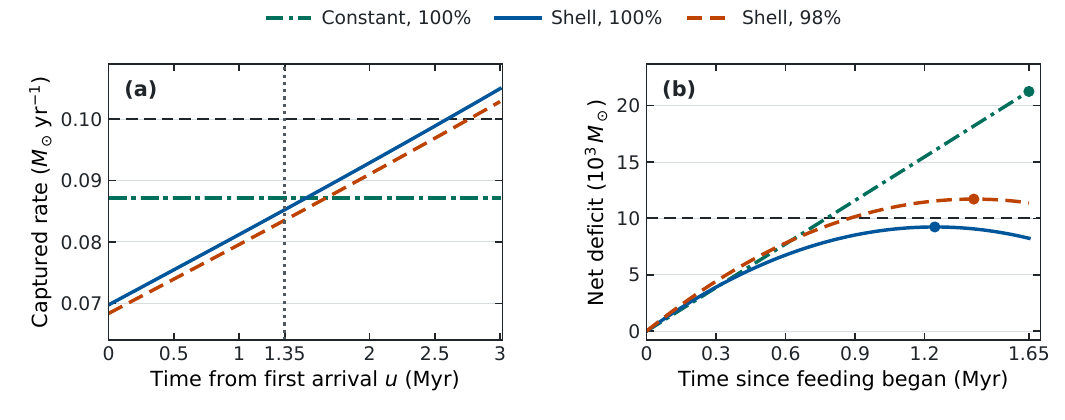}
\caption{Direct gas supply from a constant pulse and an infalling shell of equal mass and duration. All parcels have the same transit time and $p_{\rm ref}$. (a) Capture rate without returns. The vertical line marks the onset of accretion at 1.35 Myr. (b) Cumulative deficit since onset for unlimited capacity. The peak gives the required initial reserve. The horizontal line marks $10^4\,\Ms$.}\label{fig:shell}\end{figure*}

To vary only the arrival times, we assign the shell in Section~\ref{sec:shell} the same $p_{\rm ref}$ and transit time and start accretion at $s=L-D=1.35$ Myr. The capture rate $\zeta p_{\rm ref}S_{\rm sh}(u)$ rises throughout the pulse. For the capture fractions considered here the cumulative deficit peaks when this rate reaches $m_\star$ after $s$. At full capture the rate exceeds the target for only the final 0.406 Myr. A reserve of about $9{,}239\,\Ms$ suffices (Figure~\ref{fig:shell}). By the onset of accretion $104{,}593\,\Ms$ has arrived. With a capacity of $10^4\,\Ms$, we must divert $94{,}593\,\Ms$ before accretion begins. At $\zeta=0.98$ the required reserve increases to about $11{,}710\,\Ms$. A $10^4\,\Ms$ reservoir requires a capture fraction of at least about 0.99354. The calculation neglects leakage and the gravity of the stored gas.

A common delay shifts $t_a$ without changing the required reserve if accretion shifts by the same amount. To vary the relative arrival times, we fix the start and delay by $\Delta$ only the gas originally due at or after $u=s$. The reservoir is full at $s$ and supplies the entire accretion rate for $\Delta$ before the original deficit recurs. If the delayed supply reaches the target rate before accretion ends, Equation~(\ref{eq:store}) gives
\[
 C_{\rm req}(\Delta)=C_{\rm req}(0)+m_\star\Delta .
\]
At full capture the undelayed rate reaches $m_\star$ at $u=2.594$ Myr. The $761\,\Ms$ margin in a $10^4\,\Ms$ reservoir permits an additional delay of only 7.61 kyr (Figure~\ref{fig:shock}b). This limit applies to the imposed shift in relative arrival times and gives no general bound on the postshock cooling time.

For this shell at the fixed start the minimum product $\zeta p$ is 0.288522. Reducing capture to 99\% raises the required reserve to $10{,}432\,\Ms$. At full capture and fixed $I_J=4.12168$, raising $\epsilon_{\rm lock}$ from 0.300 to 0.302 raises it to $10{,}212\,\Ms$. Changing the Jeans threshold alone has less effect on this density history. Even taking $I_J=4.12458$, its upper bound, requires only $9339\,\Ms$ at $\epsilon_{\rm lock}=0.30$.

The calculation stops interception at 8.21 pc. If interception continued at the same efficiency with no change in travel time, an additional exposure $\Delta I_J=-\ln(0.99354049)/0.30=0.0216$ would consume the margin. At $\nh=10^4\,{\rm cm}^{-3}$ this amounts to 9.40 kyr above the Jeans threshold. The density and the time spent above threshold along this inner path are unknown.

To test sensitivity to the end of accretion, we vary the fitted stellar mass by 3\%, the approximate accuracy quoted in Section~\ref{sec:setup}. Increasing the fitted mass by 3\% extends the draw from a $10\,\Ms$ star to 1.6994 Myr. At fixed $s$ the last 49.4 kyr fall outside the pulse, raising the required reserve to $13{,}175\,\Ms$. Starting 49.4 kyr earlier reduces it to $9982\,\Ms$. The change in the fitted mass carries no statistical interpretation.

If a smooth transonic flow at 8000 K in Equation~(\ref{eq:sonic}) supplies all gas for 3 Myr, the same $p_{\rm ref}$ gives a maximum direct mass of $154{,}883\,\Ms$. Even with unlimited capacity, the star would need gas stored earlier or returned by fragments to make up the shortfall.

For the central QSO1 mass, the slow shell model leaves $76.6-8.62-1-1.35-1.65\simeq64.0$ Myr for collapse and any further delay at $\bar\lambda=1$. With instantaneous collapse, the minimum $\bar\lambda$ is 0.829 if $z_i$ marks first entry and 0.843 if it marks release of the shell 5.96 Myr earlier.

\subsection{Minimum early return fraction}

For a constant inlet with no storage, define $F(d)$ as the fraction of intercepted mass that has returned by an additional delay $d$, with $F(\infty)=f$. All parcels follow the same delay distribution regardless of entry time. During the pulse the capture rate $\zeta S[p+(1-p)F(u)]$ is nondecreasing. After shutoff it is bounded above by $\zeta S(1-p)f$. If this bound falls below the target, accretion must end by shutoff. Provided the latest possible start $L-D$ is allowed, continuous feeding is then possible if and only if
\begin{equation}
 F(L-D)\ge\frac{m_\star/(\zeta S)-p}{1-p}
 \simeq 0.06051 ,
 \label{eq:early}
\end{equation}
where the numerical value assumes $p=p_{\rm ref}$ and $\zeta=1$. For exponential delays with $\tau=3$ Myr, equality holds at a total return fraction $f_0=0.166972966$ (rounded). At this threshold accretion must begin at $s=1.35$ Myr, by which time all $126{,}955\,\Ms$ of earlier arrivals have been diverted. With a $10^4\,\Ms$ reservoir the minimum return fraction is 6.29\% if early diversion is unrestricted. Retaining all early arrivals forces accretion to begin sooner and raises the minimum to 12.34\%.

\subsection{Local star formation at fragmentation sites}\label{sec:local}

A fraction $\phi$ of the intercepted mass forms other stars at the site of initial fragmentation. These stars may form in groups whose subsequent binding we leave unspecified. The stellar mass formed locally over the pulse and the fraction of intercepted mass returned as gas are
\begin{equation}
 M_{\rm local}=\phi(1-p)SL,\qquad f=(1-\phi)f_{\rm tr},
 \label{eq:local}
\end{equation}
where $f_{\rm tr}$ is the return fraction of the intercepted material left after local star formation. We neglect stellar mass return over the duration of the calculation. At full capture, direct gas, local stars, returning gas, and all remaining material account for fractions $p$, $(1-p)\phi$, $(1-p)f$, and $(1-p)(1-\phi)(1-f_{\rm tr})$ of the input, respectively. These fractions sum to unity.

At $p_{\rm ref}$ the intercepted mass totals $638{,}642\,\Ms$ per pulse. For $f_{\rm tr}=0.25$ and exponential delays with $\tau=3$ Myr, continuous feeding without storage requires $\phi\le1-f_0/f_{\rm tr}\simeq0.332$. This bound depends on the assumed return fraction and delay law. The cloud model leaves $\phi$ undetermined. In all cases $f$ accounts for losses to other stars. In the orbital calculation below, fragment trajectories determine the return times in place of the exponential law.

\section{Gas released by migrating fragments}\label{sec:fates}

\subsection{Fragment formation and orbital drift}

We first set $\phi=0$ and follow the intercepted gas to 0.1 pc. We use the constant inlet rate $S$, the slower molecular path, and the fixed trial dark matter profile throughout this section. At cloud age $b$, the cumulative fraction of the intercepted mass is $[1-p(b)]/(1-p_{\rm ref})$. We divide this distribution into $N$ equal parts and evaluate $b$, the cloud radius $R$, and the clump mass $m=M_J(b)$ at each midpoint.

Each sample carries a mass $\Delta M=(1-p_{\rm ref})SL/N$ of incoming gas spread over the inlet pulse. At $N=1280$, $\Delta M=499\,\Ms$ is smaller than the lightest sampled clump ($847\,\Ms$). We weight the gas by $1/N$ regardless of $m$. The resulting mean supply history gives no probability of uninterrupted feeding in a single realization with discrete clumps.

At interception we assign the clump a circular orbit of radius $r_b=\xi R$, assuming that the gas already has the requisite position and angular momentum. The clump radius stays fixed at $a=R[m/(\delta M_g)]^{1/3}$, where $\delta$ is the density relative to the mean cloud density. Let $\eta_g$ be the fraction of $m$ drawn from the original cloud. For the orbital force we distribute the remaining cloud gas in a spherical $r^{-2}$ cusp. The mass inside $r\le R$, excluding the clump itself, is
\begin{equation}
 M=M_s(<r)+(M_g-\eta_g m)r/R+M_c .
 \label{eq:fraghost}
\end{equation}
Unless specified otherwise we take $\eta_g=1$. Intercepted gas then follows the clump as a passive tracer. We assume complete mixing and hold the clump's mass and trajectory fixed when adding the tracer. For $\eta_g=0$ the clump consists of incoming gas and the full original cloud contributes to the cusp. In both cases only incoming gas counts toward the fuel supply. Each clump has a separate background that omits the gravity of the other streams.

At $r=0.1R$ the cusp encloses 100 times as much gas as a uniform sphere of the same mass and radius. We prescribe this redistribution without calculating how it occurs. At $r_b=R$ we use the interior derivative and assume a smooth local continuation across the orbit. We initially set the central mass $M_c$ to zero in every host.

With $\Omega^2=GM/r^3$, we prescribe angular momentum loss at $\dot j=-\epsilon_j\Omega j$ for the circular specific angular momentum $j=\sqrt{GMr}$. Differentiation gives the radial drift law for both clumps and stripped gas,
\begin{equation}
 -\frac{d\ln r}{dt}=\frac{2\epsilon_j\Omega+\dot M_c/M}
 {1+\partial\ln M/\partial\ln r}.
 \label{eq:fragdrift}
\end{equation}
A static spherical core exerts no torque. We assume that other material absorbs the lost angular momentum and leave the exchange unmodeled. We use $(\xi,\delta,\epsilon_j)=(1,3,0.30)$ for Edge, $(0.25,64,0.10)$ for Quarter, and $(0.10,250,0.03)$ for Inner. The loss time in orbital periods, $1/(2\pi\epsilon_j)$, is 0.53, 1.59, and 5.31, respectively. The circular approximation is least secure in Edge.

\begin{figure*}[!tp]\centering
\includegraphics[width=0.965\textwidth,height=.67\textheight,keepaspectratio]{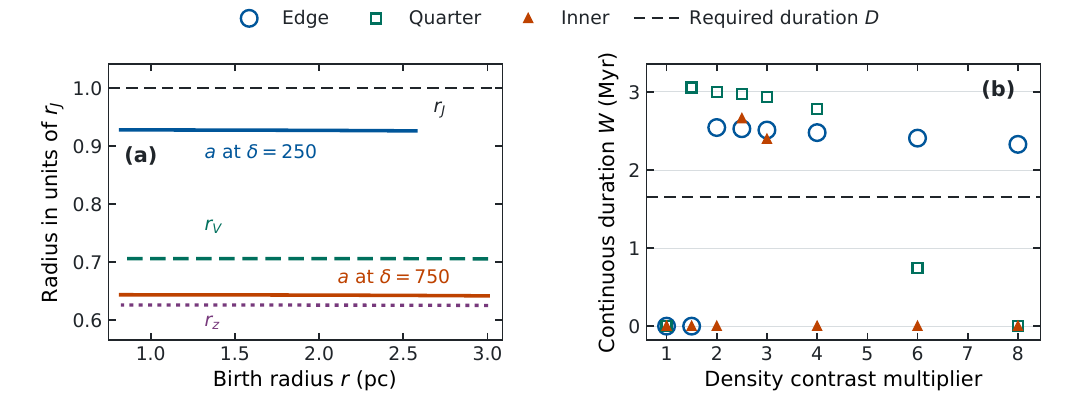}
\caption{Clump sizes and tidal limits without a central point mass. (a) Clump radii at formation for two density contrasts in the Inner model. The three limits are the radial saddle distance $r_J$, the equal-volume radius $r_V=V^{1/3}r_J$, and the polar radius $r_z$. Of 1280 samples per case, only those satisfying the local cuts at formation appear here. (b) Duration at or above the target rate under the volume criterion for eight multiples of each reference contrast in Table~\ref{tab:lobe}. Each point uses 2560 samples. The line marks the required duration $D$.}\label{fig:lobe}\end{figure*}

\subsection{Three-dimensional tidal limits}

In a local rotating frame the radial tidal eigenvalue is $\mathcal T=\Omega^2-\Phi''=G(3M-\partial M/\partial\ln r)/r^3$. The tangential and vertical eigenvalues are zero and $-\Omega^2$, respectively \citep[][Equations~10--17]{renaud}. The radial criterion requires $a\le r_J$, where $r_J=(Gm/\mathcal T)^{1/3}$ is the distance to the saddle. With the origin at the clump center, the exterior effective potential $-Gm/|\boldsymbol r|-\mathcal T X^2/2+\Omega^2 Z^2/2$ takes the value $-3Gm/(2r_J)$ at the saddle. Along a unit vector $\boldsymbol n$, the critical equipotential lies at a distance $z r_J$ from the center, where $z$ is the smallest positive root of
\begin{align}
 (n_X^2-q_t n_Z^2)z^3-3z+2&=0,\nonumber\\
 q_t=\Omega^2/\mathcal T,\qquad V(q_t)&=\langle z^3\rangle .
 \label{eq:fragvol}
\end{align}
The coordinates $X$ and $Z$ are radial and vertical, respectively, and the brackets denote an average over solid angle. The volume criterion requires $a^3\le V r_J^3$. The sphere criterion limits the radius to the shortest distance to the surface, given by the polar root. All three criteria test instantaneous geometry in the local monopole approximation. In a time-dependent host we do not assume that the Jacobi integral is conserved.

We restrict the local approximation to trajectories satisfying $a\le0.3r$ and $10m\le M$ through gas release. These cuts alone give no accuracy estimate for the local expansion. We leave the fate of clumps that overflow at formation unresolved. For later overflow we release all remaining gas once $\int\sqrt{\mathcal T}\,dt=1$ within a single uninterrupted episode. At clump age $\tau$ before release, the remaining gas fraction is $g=\exp[-0.1\tau\sqrt{\delta}/t_{\rm ff,g}(b)]$. The fraction $1-g$ forms stars during migration. We assume that these stars remain with the gas until release and neglect further star formation after disruption.

We exclude unresolved trajectories, including those of clumps that arrive intact. In a fixed host each released stream supplies gas at $(1-p_{\rm ref})Sg/N$ for a duration $L$ upon arrival at 0.1 pc. The orbital calculation assigns released gas its own propagation time. Some of this gas can precede the direct stream in this orbital model. We discard those early arrivals and count the supply from $t_p=t_{\rm pass}+1\,{\rm Myr}$ onward. The longest uninterrupted interval thereafter at or above the target rate defines $W$. Equation~(\ref{eq:fixedflux}) sums the contributions of the released streams.

\par\medskip\noindent\begin{minipage}{\columnwidth}\centering
\captionof{table}{Duration of steady supply under tidal limits}\label{tab:lobe}
{\footnotesize\setlength{\tabcolsep}{1.2pt}\renewcommand{\arraystretch}{1.12}
\begin{tabular*}{.997\linewidth}{@{\extracolsep{\fill}}lrrrrr@{}}\hline\hline
Host & $\delta_0$ & Radial & Volume & Volume & Sphere \\ & & $\delta_0$ & $\delta_0$ & $3\delta_0$ & $3\delta_0$\\ \hline
Edge & 3 & 2.541 & 0.000 & 2.512 & 2.535\\
Quarter & 64 & 3.000 & 0.000 & 2.937 & 2.991\\
Inner & 250 & 2.639 & 0.000 & 2.398 & 0.000\\
\hline\end{tabular*}}\par\smallskip
{\footnotesize\raggedright\emph{Note.} Each entry gives the longest uninterrupted interval $W$ in Myr with a supply of at least $0.10\,\rate$. We prescribe internal support in fixed hosts with no central mass, assume full capture and allow no storage. Each run uses 1280 samples and 1600 radial steps. A zero means that the channel never sustains the target rate.\par}\end{minipage}\par\medskip

With full capture and no storage, all three reference cases sustain the target rate for longer than $D$ under the radial criterion (Table~\ref{tab:lobe}). Under the volume criterion every clump satisfying the local size and mass cuts already overflows at formation, leaving its subsequent evolution undetermined. The gas cusp and size cut alone imply
\begin{equation}
 (a/r_J)^3\ge\frac{2[1-\delta(0.3\xi)^3]}{\delta\xi^2} .
 \label{eq:fragfloor}
\end{equation}
For Edge, Quarter, and Inner the respective lower bounds are approximately 0.613, 0.487, and 0.795, all above $V(0)=0.38017$ (Appendix~\ref{app:fates}).

At three times the reference contrasts, all three cases sustain the required duration under the volume criterion (Figure~\ref{fig:lobe}). For Inner at $\delta=750$, setting $\eta_g=0$ in Equation~(\ref{eq:fraghost}) changes $W$ from 2.398 to 2.402 Myr on the grid of Table~\ref{tab:lobe}. This model still fails the sphere criterion. Even the lower bound of 0.261 on $(a/r_J)^3$ exceeds the limit of 0.211 for a uniform fluid ellipsoid at rest in the rotating frame with aligned axes, isotropic pressure, and constant surface pressure (Appendix~\ref{app:fates}). The volume test alone cannot distinguish among deformation, contraction, and mass loss at formation.

Including pressure on the perturbation scale changes the clump masses. When both interception and formation use $M_{J,{\rm eff}}$ from Equation~(\ref{eq:effective}) at $\chi_P=0.05$, the smallest clump exceeds the Inner size limit of $5417\,\Ms$ at $\delta=250$. At 750 some clumps meet the size cut, but none meet the release conditions under the volume criterion. The remaining calculations use $\chi_P=0$.

\subsection{Stellar growth and the power required for clump support}\label{sec:oneclock}

We compare two Inner models that differ in both density and geometry, the radial case at a contrast of 250 and the volume case at 750. Measuring time from the onset of accretion, we set $w=u-s$ and $[w]_+=\max(0,w)$. Each host follows the trial growth history $M_c=10\,\Ms+m_\star\min(D,[w]_+)$, with no additional fuel from the background. Gas entering at $x$ joins a newly formed clump at $w=x+b-t_p-s$. The central star increases the radial tide by $3GM_c/r^3$ relative to the fixed host. At formation the tidal criterion limits the central mass to $M_{\rm lim}$. Under the radial criterion the largest such limit among clumps satisfying the size cut is $13{,}736\,\Ms$, excluding contributions from clumps formed more than 0.1373 Myr after stellar growth begins.

Backward integration of Equation~(\ref{eq:fragdrift}) from each arrival bin boundary gives the corresponding intervals of entry time. We intersect these intervals with $[0,L]$ and the entry times that permit clump formation, then weight the overlap by the surviving gas fraction. When clumps and stripped gas experience the same torque law, the release radius affects only the gas yield along trajectories that supply the star.

\begin{figure*}[!tp]\centering
\includegraphics[width=0.965\textwidth,height=.67\textheight,keepaspectratio]{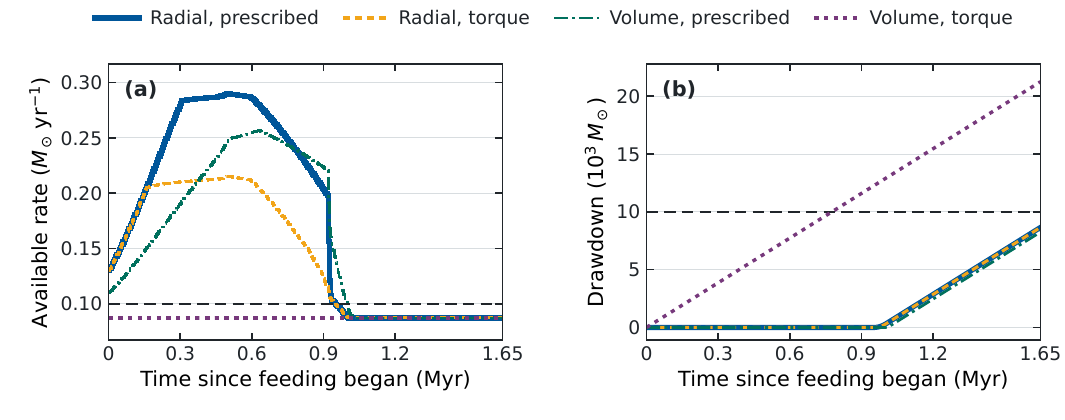}
\caption{Gas supply during stellar growth for accretion beginning at $s=0.50$ Myr. (a) Mean rates in 5 kyr bins for the Inner radial ($\delta=250$) and volume ($\delta=750$) models. The torque models require orbital work to replace all energy dissipated at fixed temperature. (b) Cumulative demand minus cumulative arrivals, less the running minimum of that difference. The peak sets the lower bound on capacity. The two radial curves in (b) coincide. Horizontal lines mark the target rate in (a) and a capacity of $10^4\,\Ms$ in (b). Both panels assume full capture and a passive, lossless reservoir.}\label{fig:power}\end{figure*}

\par\medskip\noindent\begin{minipage}{\columnwidth}\centering
\captionof{table}{Gas return and storage during accretion}\label{tab:power}
{\footnotesize\setlength{\tabcolsep}{1.2pt}\renewcommand{\arraystretch}{1.12}
\begin{tabular*}{.997\linewidth}{@{\extracolsep{\fill}}lrlrrr@{}}\hline\hline
Test & $s$ & Support & Return & $C_-$ & $C_+$\\ \hline
Radial & 0.50 & Fixed & 145,804 & 8,656 & 8,721\\
Radial & 0.50 & Torque & 94,048 & 8,656 & 8,721\\
Radial & 1.35 & Fixed & 135,092 & 11,480 & 11,546\\
Radial & 1.35 & Torque & 84,597 & 11,572 & 11,637\\
Volume & 0.50 & Fixed & 114,212 & 8,249 & 8,314\\
Volume & 0.50 & Torque & 0 & 21,253 & 21,254\\
Volume & 1.35 & Fixed & 103,797 & 10,281 & 10,346\\
Volume & 1.35 & Torque & 0 & 21,253 & 21,254\\
\hline\end{tabular*}}\par\smallskip
{\footnotesize\raggedright\emph{Note.} The Inner model uses $\delta=250$ for the radial test and 750 for the volume test. Times are in Myr and masses in $\Ms$. Return counts only gas released by fragments that arrives during accretion. Fixed prescribes internal support. Torque supplies the dissipation rate at fixed temperature with $\ell_d=a$. With full capture and a passive lossless reservoir, $C_-\le C_{\rm req}\le C_+$. We round the bounds outwards and use 1280 samples and 330 bins of 5 kyr.\par}\end{minipage}\par\medskip

With internal support prescribed independently of its source, full capture of the direct stream at $P=S p_{\rm ref}$ fills a passive $10^4\,\Ms$ reservoir before either start. Surplus gas may leave the reservoir. Both models sustain accretion for $s=0.50$ Myr and fall short for $s=1.35$ Myr (Table~\ref{tab:power}). The capacity bounds allow arrivals at any time within each 5 kyr bin (Appendix~\ref{app:fates}).

At fixed formation temperature we set the one-dimensional velocity dispersion by $\sigma^2=[Gm/(5a)-c_s^2]_+$. For a driving scale $\ell_d$ and rms speed $\sqrt3\sigma$, we estimate the decay time as $t_d=\ell_d/(\sqrt3\sigma)$ \citep[cf.][Equations~13 and 20]{maclow}. We assume that maintaining the dispersion requires a specific power $3\sigma^2/(2t_d)$ and take $\ell_d=a$ unless otherwise stated. We allow up to unity coupling of orbital work to the clump. Material absorbing angular momentum may carry away some of the energy. We exclude explicit time variation of the potential as a heat source. At formation the power requirement per unit initial mass is
\begin{equation}
 \mathcal D=\frac{3\sqrt3\sigma^3}{2\ell_d}\le
 \Omega|\dot j|=\epsilon_j\frac{(GM)^{3/2}}{r_b^{5/2}} .
 \label{eq:fragpower}
\end{equation}
For each sample we first maximize the available power by setting $M_c=M_{\rm lim}$. Under the volume criterion with $\ell_d=a$, the smallest ratio of dissipation to available power is 1.130 for $N=1280$ and 1.129 for $N=40960$. No sample passes. Direct gas alone requires a reserve of about $21{,}253\,\Ms$. In the radial model we apply the tidal and power criteria at the actual formation time. For $s=0.50$ Myr the power requirement reduces the returned mass from $145{,}804$ to $94{,}048\,\Ms$ without changing the late deficit that sets the capacity (Figure~\ref{fig:power}). The radial test permits continuous feeding in this case, although the clumps already fail the volume test at formation.

Changing only the driving scale to the diameter, $\ell_d=2a$, halves $\mathcal D$. We repeat the volume calculation with full capture and lossless storage. For $s=0.50$ Myr, 1280 samples, 320 radial steps, and 330 time bins give a return of $22{,}415\,\Ms$ and capacity bounds of $9080$--$9146\,\Ms$, rounded outward. The calculation with 2560 samples, 480 steps, and 660 bins gives $22{,}359\,\Ms$ and $9080$--$9114\,\Ms$. A $10^4\,\Ms$ reservoir now suffices. For $s=1.35$ Myr the lower bound still exceeds $11{,}344\,\Ms$ on both grids. This test leaves the driving scale undetermined.

\subsection{Dissipative heating and radiative cooling}\label{sec:fragheat}

At fixed temperature the dissipated energy must leave the clump. At the end of the molecular path with $\delta=750$, we express specific power in $({\rm km\,s^{-1}})^2\,{\rm Myr}^{-1}$. The available power for a $10\,\Ms$ star is 322. The initial dissipation rate is 488 for $\ell_d=a$ and 244 for $\ell_d=2a$. Both rates exceed the radiative cooling rate of 2.84. Maintaining the temperature and velocity dispersion requires an additional energy sink in either case.

We return to $\ell_d=a$ and allow all dissipated energy to heat the gas. We retain $c_s^2+\sigma^2=Gm/(5a)$ and evaluate the same cooling law at the density of the remaining gas. Orbital work then compensates for radiative losses (Appendix~\ref{app:fates}). At the fixed initial density the example reaches thermal balance at 600 K with a loss rate of 233 in the same units. With gas depletion included, 341 of 912 candidate bins satisfy a sufficient condition on the power for at least one allowed central mass.

At full capture and $s=0.50$ Myr, a capacity of $9633\,\Ms$ suffices for direct gas plus this subset of returns. With 2560 samples and 2.5 kyr bins, $9600\,\Ms$ suffices. For the later start the same subset requires at least $11{,}344\,\Ms$ on the finer grid. Thus at $\ell_d=a$ the early result depends on whether the gas retains the dissipated heat. The energy and mass budgets leave the fluid equilibrium constraint unchanged.

\subsection{Competition between local star formation and central accretion}

We allocate a fraction $\phi$ of each intercepted mass interval to local star formation as in Equation~(\ref{eq:local}). The remaining gas samples the original clump masses and orbits. We multiply each returning stream's statistical weight by $1-\phi$, with individual clump sizes unchanged. Only the migrating component forms additional stars according to $g$. We exclude these later stars from $M_{\rm local}$ and hold the potential, torques, and radiation field fixed to isolate competition for gas from feedback.

\par\medskip\noindent\begin{minipage}{\columnwidth}\centering
\captionof{table}{Gas available after local star formation}\label{tab:stars}
{\footnotesize\setlength{\tabcolsep}{1.2pt}\renewcommand{\arraystretch}{1.12}
\begin{tabular*}{.997\linewidth}{@{\extracolsep{\fill}}rrrrr@{}}\hline\hline
$\phi$ & $M_{\rm local}$ & Return & $C_-$ & $C_+$\\ \hline
0.00 & 0 & 21,535 & 9,567 & 9,600\\
0.20 & 127,728 & 17,228 & 9,842 & 9,875\\
0.25 & 159,660 & 16,151 & 9,936 & 9,969\\
0.30 & 191,593 & 15,074 & 10,046 & 10,079\\
\hline\end{tabular*}}\par\smallskip
{\footnotesize\raggedright\emph{Note.} Masses are in $\Ms$. $M_{\rm local}$ counts stars formed locally from gas admitted during the 3 Myr pulse. Return includes only gas that returns during the 1.65 Myr of accretion. The Inner model uses the volume test at $\delta=750$ and allows dissipated heat to support fragments. Accretion begins at $s=0.50$ Myr. The bounds assume full capture and a passive lossless reservoir, with 2560 samples and 660 time bins.\par}\end{minipage}\par\medskip

With only the selected streams, a $10^4\,\Ms$ reservoir sustains accretion for $\phi=0.20$ and runs dry for $\phi=0.30$ at all three resolutions (Table~\ref{tab:stars}). On the finest grid at $\phi=0.30$, the initial stock plus all arrivals during accretion exceeds demand by $3{,}821\,\Ms$ before overflow. Gas lost to early overflow cannot cover the final deficit. If we reassign $200\,\Ms$ of otherwise uncounted gas to a uniform return over the draw, the capacity bounds fall to $9936$--$9969\,\Ms$. This redistribution tests sensitivity to omitted streams. The orbital calculation does not predict such a return.

We also repeat the calculation of Table~\ref{tab:stars} with $\eta_g=0$ and no added return. At $\phi=0$ the returned mass rises from $21{,}535$ to $21{,}700\,\Ms$. The capacity bounds are $9843$--$9876\,\Ms$ for $\phi=0.20$ and $10{,}047$--$10{,}080\,\Ms$ for $\phi=0.30$. Changing the mass assigned to the smooth cusp preserves both outcomes.

The fraction $\phi$ applies to all gas intercepted from the pulse, including gas intercepted before central accretion. With immediate conversion at interception, gas entering at $x$ forms local stars at $x+b$. We average the duration of overlap between $[b,b+L]$ and $[t_p+s,t_p+s+D]$ over the samples and divide by $L$. For $s=0.50$ Myr only 8.84\% of $M_{\rm local}$ forms during central accretion. The rest forms earlier. These masses leave the number of stars and the formation of a bound cluster undetermined.

\subsection{Incomplete capture, leakage, and reservoir gravity}

For the early start in the radial model we set $\phi=0$ and retain orbital driving at fixed temperature with $\ell_d=a$. At 98\% capture of both streams and zero leakage, the required capacity falls within $9889$--$9963\,\Ms$ on the 5 kyr grid. Combining adjacent bins raises the sufficient capacity to $10{,}036\,\Ms$, so the coarser grid cannot resolve whether the reservoir suffices. At full capture the 5 kyr calculation establishes continuous feeding for $t_{\rm loss}\ge2.775$ Myr, including 3 Myr. In each separate test direct gas alone fills the reservoir before $s=0.50$ Myr.

When $\zeta=0.98$ and $t_{\rm loss}=3$ Myr apply together, the reservoir runs dry. The final bin containing returns ends at $w=1.005$ Myr. To sustain accretion thereafter, Equation~(\ref{eq:leak}) requires a reserve of
\begin{equation}
 (m_\star-0.98P)t_{\rm loss}
 \left[e^{0.645\,{\rm Myr}/t_{\rm loss}}-1\right]
 \simeq10{,}523\,\Ms
\end{equation}
at the end of that bin.

A full $10^4\,\Ms$ reservoir distributed uniformly within a sphere of radius 0.1 pc would have a free-fall time of $5.24$ kyr. Retention for 3 Myr would require support against self-gravity for hundreds of free-fall times. Suppose that stars form in this fixed-radius sphere at $0.1 B/t_{\rm ff}(B)$, where $t_{\rm ff}(B)=t_{\rm ff}(C)\sqrt{C/B}$. During the final 0.645 Myr without returns, full capture and no other losses give a depletion time for an initially full reservoir of
\begin{equation}
 \int_0^C \frac{dB}{m_\star-P+0.1B/t_{\rm ff}(B)}
 =0.208\,{\rm Myr}.
 \label{eq:tail}
\end{equation}
Neglecting star formation in a passive reservoir can lead to a large overestimate of the feeding time. The illustrative efficiency here is independent of $\phi$.

Including stored gas in the central monopole changes the outcome at 98\% capture without leakage. Even with a generous upper bound on late returns, the required reserve exceeds $10^4\,\Ms$ at $w=0.955$ Myr on all four grids (Appendix~\ref{app:fates}). The lower bound exceeds capacity by less than 0.5\%. The calculation leaves the case of a spatially extended reservoir unresolved.

\section{Gas arrival times in an evolving dark matter core}\label{sec:wave}

The first parcel's transit time sets the onset of direct supply. Differences in transit time between parcels change the arrival rate. We evolve the dark matter field, retain the compression law in Equation~(\ref{eq:traj}) with molecular cooling, and prescribe the return of intercepted gas independently of the fragment orbits.

\begin{figure*}[!tp]\centering
\includegraphics[width=0.965\textwidth,height=.67\textheight,keepaspectratio]{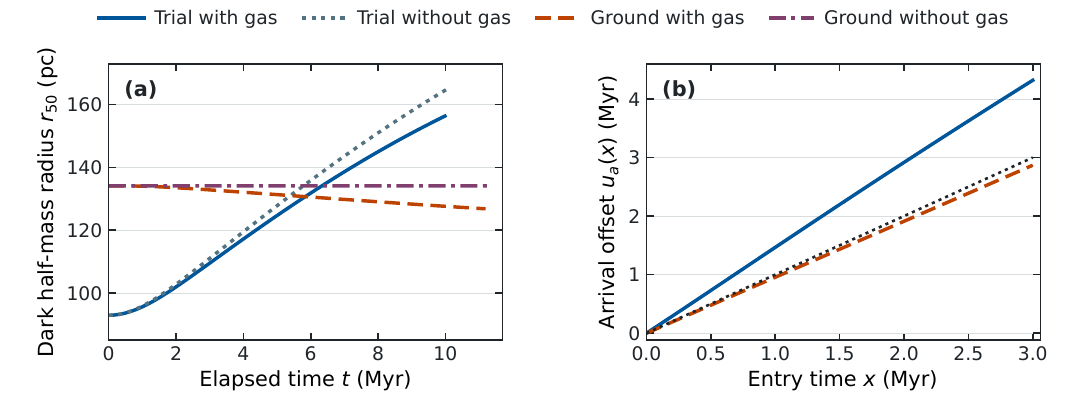}
\caption{Gas transit through two cores of equal mass. (a) Dark matter half-mass radius through the first cloud compression in each run, with and without the gas term in the wave equation. (b) Time since the first direct arrival as a function of entry time for $\mu=0$ with gas gravity. The dotted diagonal corresponds to a constant transit time. Only the reference cloud contributes to the gas potential. The inlet radius is 64 pc in all runs.}\label{fig:wave}\end{figure*}

\subsection{Response of two initial profiles to cloud gravity}

We allow the two dark matter profiles in Figure~\ref{fig:virial} to evolve under gravity. The trial profile in Equation~(\ref{eq:profile}) and the isolated ground state have the same total mass $M_s$ and particle mass $m_\chi$. Each starts with a spatially uniform phase. With $q_\chi=\hbar/m_\chi$, the initial gradient energy and gravitational self-energy are
\begin{align}
 K&=\frac{q_\chi^2}{2}\int |\nabla\sqrt{\rho_s}|^2\,d^3r,\nonumber\\
 W_s&=-G\int\frac{M_s(<r)}{r}\,dM_s .
\end{align}
The initial virial ratio of the trial profile, $2K/|W_s|=1.44$, exceeds the isolated equilibrium value of unity. For the ground state, we iterate the lowest radial eigenfunction and its gravitational potential at fixed mass. The density falls to half its central value at 91.6 pc. We place the gas inlet at 64 pc for both profiles.

We define the radial amplitude $U$ by $4\pi r^2\rho_s=M_s|U|^2$, with normalization $\int |U|^2\,dr=1$. Its evolution obeys
\begin{align}
 iq_\chi\partial_t U&=-\frac{q_\chi^2}{2}\partial_r^2 U+(\Phi_s+\Phi_b)U,\nonumber\\
 \partial_r\Phi_s&=\frac{GM_s}{r^2}\int_0^r |U(r',t)|^2\,dr'.
 \label{eq:wave}
\end{align}
We switch on the gas potential $\Phi_b$ at $t=0$. The sole source of $\Phi_b$ is the uniform reference cloud, whose radius follows Equation~(\ref{eq:traj}) with the instantaneous dark mass inside the cloud. Once the hydrogen nucleus number density reaches $10^4\,{\rm cm}^{-3}$, the radius remains fixed at 8.21 pc. The control runs omit $\Phi_b$ from Equation~(\ref{eq:wave}) and retain gas gravity in the compression law.

We evolve the wave with a split-step sine transform, imposing $U=0$ at the origin and at the reflecting outer boundary at 1024 pc. The radial spacing is 0.25 pc and the time step is 0.001 Myr. The final cloud radius spans about 33 radial cells. We prescribe the subsequent gas transport to the aperture.

Figure~\ref{fig:wave} tracks the dark matter half-mass radius $r_{50}$ until the reference cloud reaches 8.21 pc in each run. The trial profile expands from 92.9 to 156.4 pc with gas gravity and to 165.5 pc in the control. Its initial departure from virial equilibrium drives expansion even in isolation. The ground state retains its initial radius of 134.2 pc in the control. Adding the gas potential reduces this radius to 126.8 pc.

\subsection{Arrival rates from successive gas entries}

We launch 301 trajectories at intervals of 0.01 Myr. Within each run, all parcels sample the same evolving field and use $M_g$ in the compression law. We initially neglect interactions between parcels. The parcels contribute no additional mass to the wave potential. For entry at $x$, the direct arrival time and the time relative to the first arrival are
\begin{align}
 \mathcal A(x)&=x+t_{\rm pass}(x)+\tau_{\rm inner},\nonumber\\
 u_a(x)&=\mathcal A(x)-\mathcal A(0).
\end{align}
We set $\tau_{\rm inner}=1$ Myr and $t_a=t_r=\mathcal A(0)$. A parcel reaches $y=\ln(\nh/n_0)$ at absolute time $\theta(y,x)$, where $\theta(0,x)=x$ and $\partial_y\theta=t_{\rm comp}(y,\theta)$. Differentiating with respect to entry time gives $\partial_y\ln(\partial_x\theta)=\partial_t t_{\rm comp}$. Integrating along the trajectory with $M_{\rm tot}(r,t)=M_g+M_s(<r,t)$ gives
\begin{equation}
 \ln\mathcal A'(x)=-\frac{1}{2}
 \int_x^{x+t_{\rm pass}(x)}
 \left.\partial_t\ln M_{\rm tot}\right|_r\,dt .
 \label{eq:jacobian}
\end{equation}
We evaluate the partial derivative at fixed radius along the trajectory. For a smooth compression law of this form, $\mathcal A'>0$ preserves entry order. A static field gives $\mathcal A'=1$. If the enclosed mass decreases at each radius along the path, successive arrivals spread apart.

The 3 Myr pulse spans $W_p=u_a(L)=4.319$ Myr on arrival in the expanding trial profile. Gas gravity narrows the pulse to 2.869 Myr for the wave initialized in the isolated ground state. Equation~(\ref{eq:jacobian}) depends on the enclosed mass history. A time-dependent collisionless halo could also change the pulse width.

Let $S_{\rm in}(x)$ denote the mass flux through the inlet on $[0,L)$ and $p_e(x)$ the fraction of that flux reaching the aperture directly, as calculated from Equation~(\ref{eq:massflow}). The intercepted mass per unit entry time is $Q(x)=S_{\rm in}(x)[1-p_e(x)]$. For increasing $u_a$ and exponentially distributed return delays, mass conservation gives the direct and return rates $P$ and $R_f$ before capture,
\begin{align}
 P[u_a(x)]&=\frac{S_{\rm in}(x)p_e(x)}{u_a'(x)},\nonumber\\
 R_f(u)&=\frac{f}{\tau}\int_{u_a(x)\le u}Q(x)
              e^{-[u-u_a(x)]/\tau}\,dx .
 \label{eq:packet}
\end{align}
The integral runs over entries in $[0,L)$. The direct rate vanishes outside $[0,W_p)$. Integrating $\zeta(P+R_f)$ from $u=0$ gives $A(u)$ in Equation~(\ref{eq:store}). With unit yield and full capture, the integrated supply equals the mass admitted at the inlet.

\subsection{Inlet flux and minimum return yield}

Table~\ref{tab:wave} gives the minimum return yields for exponential delays with $\tau=3$ Myr, full capture, unrestricted diversion before feeding, and no storage. We interpolate arrival times and surviving fractions with cubic splines and integrate the return kernel over entry time. For each yield we search all starts from the first direct arrival onward for an interval of length $D$ with $P+R_f\ge m_\star$ throughout. Bisection gives the threshold. Doubling the radial spacing, time step, and entry interval changes each of the six thresholds by less than 0.003 percentage points and each arrival span by less than 16 yr.

With $S_{\rm in}=S$, the direct masses agree within 1\%. The minimum yields are 31.73\% for the ground state and 55.62\% for the trial profile. Fixing both survival fraction and transit time at their first-parcel values in the trial profile gives 31.57\%. Varying the transit time alone raises the threshold to 53.08\%, accounting for most of the increase.

\par\medskip\noindent\begin{minipage}{\columnwidth}\centering
\captionof{table}{Arrival times and gas return in an evolving core}\label{tab:wave}
{\footnotesize\setlength{\tabcolsep}{1.2pt}\renewcommand{\arraystretch}{1.12}
\begin{tabular*}{.997\linewidth}{@{\extracolsep{\fill}}llrrrrr@{}}\hline\hline
State & Inlet & $\mu$ & Input & Direct & $W_p$ & $f_{\min}$\\ \hline
Ground & Imposed & 0 & 900,000 & 214,103 & 2.869 & 31.73\\
Trial & Imposed & 0 & 900,000 & 212,520 & 4.319 & 55.62\\
Ground & Common & 0 & 686,008 & 163,198 & 2.869 & 71.29\\
Trial & Common & 0 & 686,008 & 161,966 & 4.319 & 89.62\\
Ground & Common & 0.75 & 686,008 & 186,656 & 1.526 & 81.68\\
Trial & Common & 0.75 & 686,008 & 187,378 & 2.761 & 61.54\\
\hline\end{tabular*}}\par\smallskip
{\footnotesize\raggedright\emph{Note.} Masses are in $\Ms$ and the direct arrival span $W_p$ is in Myr. The minimum return yield is a percentage of intercepted gas. The direct fraction varies with entry time. The return delay has an exponential distribution with a mean of 3 Myr. We fix the inner transit time, assume full capture and allow no storage. Only the reference cloud contributes to the gas potential in the wave equation.\par}\end{minipage}\par\medskip

The imposed flux leaves the inlet density and speed unspecified. If both match those of the reference cloud, the flux through the entire inlet sphere is $S_{\rm full}=4\pi r_c^2\rho_{g,0}|\dot R|=M_g/t_{\rm comp}$ because $|\dot R|=R/(3t_{\rm comp})$. For the ground state, the spherical flux ranges from 0.227 to $0.231\,\rate$ and falls below the imposed rate throughout the pulse. To admit the same flux in both profiles within these limits, we set
\begin{equation}
 S_{\rm com}(x)=\min\{S,S_{\rm full,G}(x),S_{\rm full,T}(x)\},
\end{equation}
where G and T denote the ground state and the trial profile. The ground state sets the minimum at every sampled entry. The two runs share the inlet flux, while $\Phi_b$ follows the contraction of the reference cloud in each run. Excess gas remains outside. Each profile admits $686{,}008\,\Ms$ and delivers less than $165{,}000\,\Ms$ directly. Without storage, the required yields rise to 71.29\% and 89.62\%, respectively. Since $f_{\rm tr}\le1$, Equation~(\ref{eq:local}) allows at most 10.38\% of the intercepted gas to form stars locally in the trial profile, even if all remaining gas returns with the prescribed delays.

The imposed pulse carries $1.12M_g$ and the common inlet admits $0.85M_g$. At these masses, gas that entered earlier could alter the gravitational force on later parcels. We hold $S_{\rm com}$ at the values calculated above and replace $M_{\rm tot}$ in the compression law alone by
\begin{equation}
 M_{\rm eff}(r,t;x)=M_{\rm tot}(r,t)+\mu\int_0^x S_{\rm com}(v)\,dv .
\end{equation}
\begin{figure*}[!tp]\centering
\includegraphics[width=0.965\textwidth,height=.67\textheight,keepaspectratio]{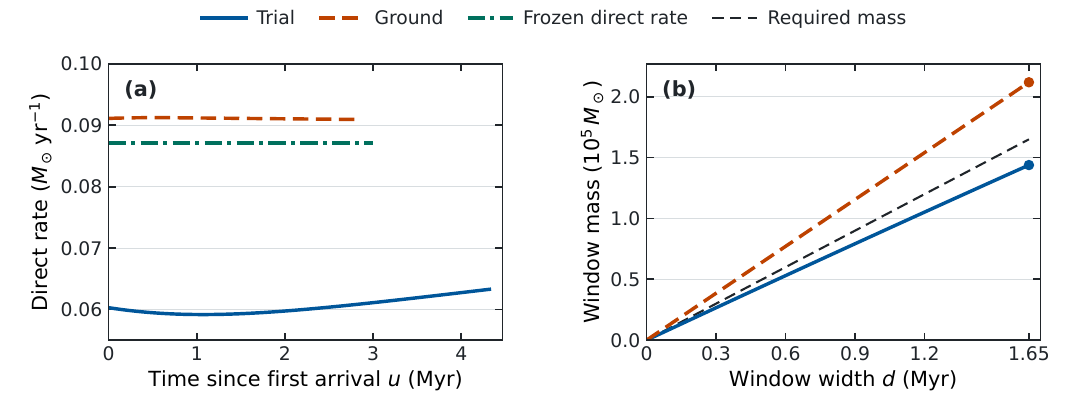}
\caption{Arrival rates and mass bounds for the imposed pulse with $p=p_{\rm ref}$ and $\mu=0$. Only transit times vary. (a) Direct rates until shutoff for the evolving cores and a static field. (b) Upper bounds on direct plus returned mass in any interval of length $d$, for yield $f_0$ and any delay distribution common to all entries. The black dashed line gives the demand $m_\star d$. Continuous feeding is impossible if the bound plus the mass in reserve at the start of the interval falls below this line. Meeting this test alone cannot establish continuity.}\label{fig:clock}\end{figure*}

We assign a fraction $\mu$ of the earlier inflow to the interior of each parcel's current radius. The preceding calculations use $\mu=0$. We recompute transit times, temperatures, and interception fractions, retaining $M_g$ in the Jeans criterion. The additional gas exerts no force on the wave in this prescription. The explicit dependence on $x$ removes the guarantee of arrival order in Equation~(\ref{eq:jacobian}). The sampled trajectories still arrive in order at $\mu=0.75$.

At $\mu=0.75$ without storage, the ground state requires a higher yield than the trial profile. Its direct rate exceeds the target until shutoff, which comes 0.1244 Myr too early even for accretion starting at the first arrival. The exponential tail alone must sustain the star through this interval. The minimum yield is $m_\star\exp[(D-W_p)/\tau]/R_1(W_p)=0.8168$, where $R_1$ is the return rate at unit yield.

Spreading the inner travel times of both streams uniformly over $1\pm0.70$ Myr reverses the ordering. With $t_a=\mathcal A(0)-0.70\,{\rm Myr}$ and $t_r=\mathcal A(0)$, the thresholds are 61.03\% for the ground state and 63.26\% for the trial profile.

At fixed inner travel time, storage alone also reverses the ordering. We repeat the six calculations in Table~\ref{tab:wave} with an initially empty, passive, lossless reservoir of capacity $10^4\,\Ms$. Optimizing the start in Equation~(\ref{eq:store}) gives minimum yields of 16.46\%, 41.39\%, 41.83\%, 68.25\%, 15.70\%, and 28.37\% in row order. For the first four rows, refining the time grid for the storage test from 100 to 25 yr changes each threshold by less than 0.001 percentage points. These yields refer to the fraction of intercepted gas that eventually returns under the exponential delay law. They place requirements on transport. The wave equation alone supplies no such yield.

For the last two rows ($\mu=0.75$), we vary the start continuously and integrate the supply separately on either side of shutoff. In the ground state the direct stream fills the reservoir before shutoff even at $s=0$. Of the $12{,}441\,\Ms$ needed thereafter, returns must supply $2441\,\Ms$. The integrated exponential tail supplies $15{,}552 f\,\Ms$.

In the trial profile, accretion starts at $s=1.139$ Myr with a full reservoir. It empties at $u=2.257$ Myr, regains $1907\,\Ms$ by shutoff, and empties again at $s+D$. Starting earlier increases the first deficit. Starting later increases the deficit over $D$ because the minimum direct rate exceeds the peak rate after shutoff. Coarsening the wave and entry grids as above changes both thresholds by less than 0.007 percentage points.

The first arrivals occur 12.192 Myr after the pulse begins in the ground state and 10.985 Myr in the trial profile. Starting accretion in both runs at the first ground-state arrival raises the trial threshold to 30.82\%.

\subsection{A lower bound on storage from arrival times}

To separate timing from variations in interception, we set $S_{\rm in}=S$, $\mu=0$, $p_e(x)=p_{\rm ref}$, and $f=f_0$, with full capture and a fixed inner travel time. Define $H(u)$ as the total inlet mass of parcels with $u_a(x)\le u$. If the extra delays are nonnegative and follow the same distribution $G_d$ at every entry time, the cumulative supply is
\begin{equation}
 A(u)=p_{\rm ref} H(u)+f_0(1-p_{\rm ref})\int H(u-d)\,dG_d(d).
\end{equation}
Let $\mathcal M_D[H]=\sup_u[H(u+D)-H(u)]$. This supremum bounds the increment of each shifted function in the integral over the feeding interval. Even if the reservoir starts full, its capacity must satisfy
\begin{equation}
 C\ge\left[m_\star D-
 \{p_{\rm ref}+f_0(1-p_{\rm ref})\}\mathcal M_D[H]\right]_+ .
 \label{eq:wavecapacity}
\end{equation}

For piecewise linear interpolation of $u_a(x)$, at least one maximizing interval has an endpoint at an arrival knot. On the finer grid, the upper bounds for 1.65 Myr are $143{,}849.35\,\Ms$ for the trial profile and $211{,}837\,\Ms$ for the ground state (Figure~\ref{fig:clock}). The trial deficit exceeds $21{,}150\,\Ms$ on both the 301-point and 151-point entry grids, ruling out a $10^4\,\Ms$ reservoir under these assumptions. The ground-state bound gives no positive lower limit on capacity.

A pooled histogram of delays cannot verify that the distribution is the same at each entry time. Correlations between entry time and extra delay can concentrate returns during feeding even when parcels return in order. One test is to divide the intercepted gas into equal masses and randomly permute their delays, assigning infinite delay to gas that never returns. Averaging over permutations gives each entry the same delay law and preserves the total yield. Permuting only finite delays would leave any variation in return fraction with entry time intact.

For a $10^4\,\Ms$ reservoir to suffice in the trial profile at this yield, the returning mass in some interval of length $D$ must exceed the permutation average for that interval by more than $11{,}150\,\Ms$. The supply must also satisfy Equation~(\ref{eq:store}) throughout the draw.

\section{Capture and storage in the central region}\label{sec:discuss}

\begin{figure*}[!tp]\centering
\includegraphics[width=0.965\textwidth,height=.67\textheight,keepaspectratio]{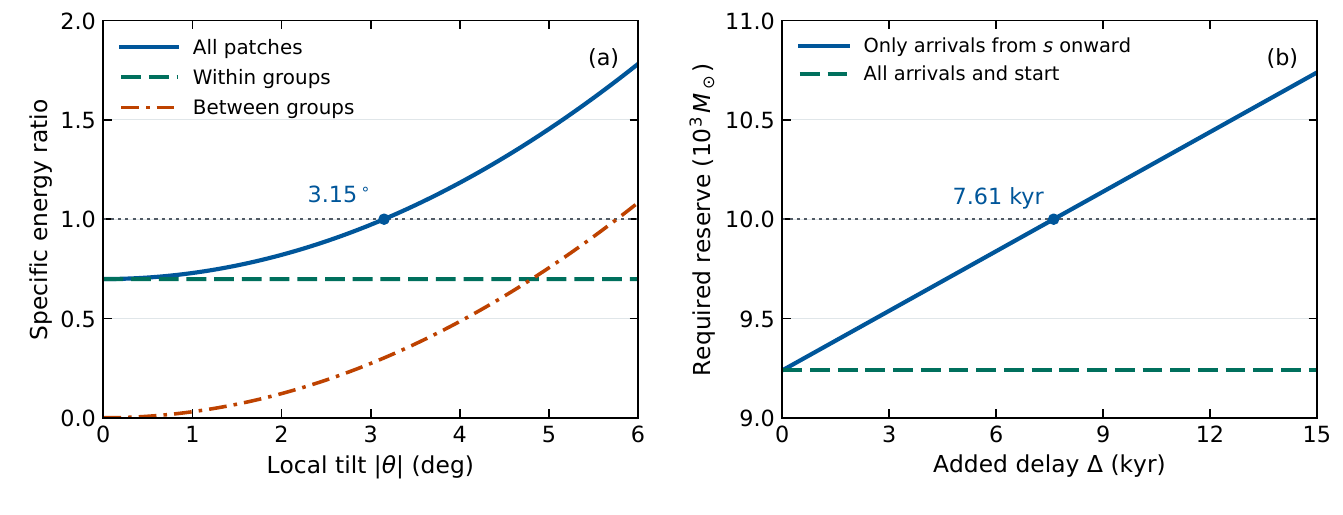}
\caption{Shock orientation and arrival time in two independent shell calculations. (a) At an incident speed of 54 km s$^{-1}$ and a dispersion of 2 km s$^{-1}$ per component, equal masses encounter oppositely tilted fronts. The solid curve gives the specific kinetic energy relative to the common mean. The dashed and dash-dotted curves give the contributions from dispersion within each group and from differences between group means. All three curves use the incident fluctuation energy as the unit. The solid curve reaches unity at $3.15^\circ$. (b) The star begins accreting at $s=1.35$ Myr with a full $10^4\,\Ms$ reservoir. For full capture and no return, a delay of 7.61 kyr uses up the reserve if applied only to arrivals due at or after $s$. Shifting all arrivals and the start together leaves the required reserve unchanged.}\label{fig:shock}\end{figure*}
\begin{figure*}[!tp]\centering
\includegraphics[width=0.965\textwidth,height=.67\textheight,keepaspectratio]{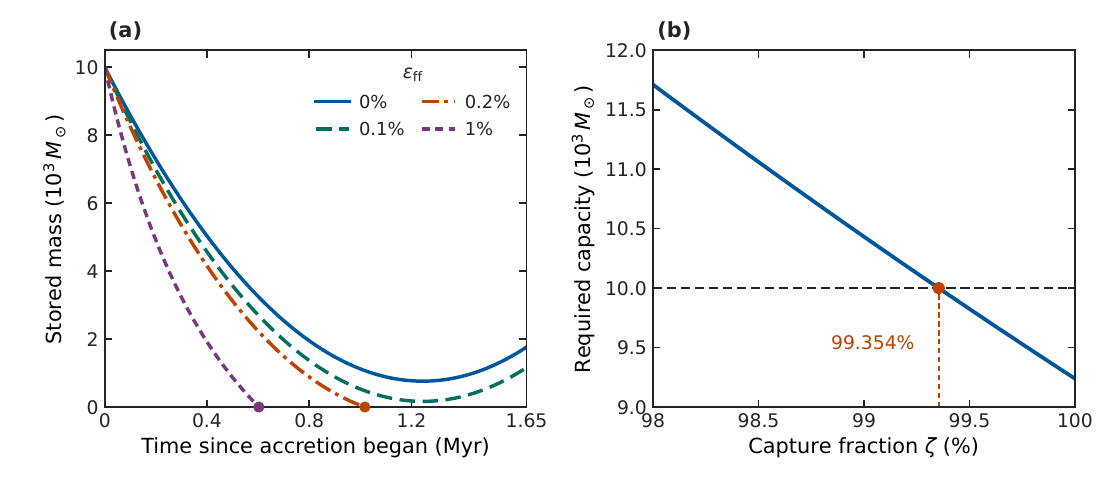}
\caption{Two tests of the shell supply for $s=1.35$ Myr, $D=1.65$ Myr and no return. (a) Gas remaining in an initially full $10^4\,\Ms$ reservoir at full capture. The labels give the fraction converted to other stars per free-fall time. Dots mark exhaustion. (b) Capacity required without star formation or leakage. The horizontal line marks $10^4\,\Ms$. The dot marks the minimum capture fraction at this capacity.}\label{fig:reserve}\end{figure*}

\subsection{Measuring gas transport from the shock to the reservoir}

A measurement of shock dissipation requires following the same gas on both sides of the front. The mass, energy and angular momentum fluxes at 64 pc would identify material already bound at entry and help quantify the energy lost on crossing. Each parcel needs a tag for its side of origin. After subtracting smooth infall and rotation on a common physical scale, one can measure the normal and tangential velocity variances in the local frame of the moving shock. This requires the speed and orientation of the front. A drop in Mach number alone could result from a rise in sound speed.

The radial kinetic energy in \citet[][Equations~19--20 and Figure~8]{tocher} uses the mean square radial speed, which includes its variance. They assign the energy left after subtracting radial motion and rotation to turbulence. At fixed mass weights and mean radial speed, damping radial fluctuations reduces the radial term. If the rotational and residual energies stay fixed, the total kinetic energy falls and the fractional contribution of the residual rises.

A second diagnostic, vorticity, can grow behind a shock where the density and pressure gradients are misaligned \citep[][Equation~13]{wise}. The exact solution in Appendix~\ref{app:shock} also allows the vorticity amplitude to grow as the fluctuation energy falls.

To test how long the reduction lasts, we propose measuring the specific fluctuation energy again after cooling and after one local eddy turnover time. Matched parcels still upstream would serve as a control for changes during the crossing. The downstream energy should remain below the upstream value for the attenuation to persist. Runs with identical initial gas in fixed and evolving dark potentials, each with and without radiative losses, could separate cooling from the work of differential gravity on the fluctuations. Each run would record the work done by differential gravity. Spatial resolution and the averaging scale should be varied independently.

Tracking the same parcels during contraction would give both the time spent above the Jeans threshold and the mass actually transferred to fragments. The fragments' initial radii and the power available to drive their internal motions enter the disruption test. Star formation near the birth site and along the migration path removes gas at different times. A joint calculation would let the wave respond to the gravity of these stars and the remaining gas. Our separate cloud and orbit calculations omit this feedback.

A parcel can cross a measuring surface inward several times. Recording its first entry, first capture, subsequent losses and recapture prevents double counting. The inferred rate also depends on the aperture and sampling interval. \citet[][Section~2.1]{woods21} measured fluxes at 0.134 pc every 10 kyr and set negative rates to zero when preparing the input for stellar evolution. In our 98\% capture case, combining adjacent 5 kyr bins into pairs leaves the storage test undecided. If a gap in supply is resolved, the effect on stellar growth still depends on how the star responds during the lull \citep[][Figures~3--4]{sakurai15}.

\subsection{Capture and star formation during accretion}\label{sec:two}

For the rising shell in Figure~\ref{fig:shell}, some of the direct stream can escape capture. Other stars can consume gas that has already been stored. To vary both losses, we fix $p=p_{\rm ref}$, exclude returns and linear leakage, and distribute the stored gas uniformly within 0.1 pc as in Equation~(\ref{eq:tail}). Its self-gravity sets the free-fall time but does not affect the incoming stream. Let $\epsilon_{\rm ff}$ be the fraction converted into other stars per instantaneous gas free-fall time in the reservoir. The earlier fraction $\phi$ applies at the sites of fragmentation.

Write $q_\zeta(u)=\zeta p_{\rm ref} S_{\rm sh}(u)$, with $q_\zeta=0$ after the last arrival at $L=3$ Myr. During the draw, the mass $B$ left for the central star satisfies
\begin{align}
 \dot B &= q_\zeta(u)-m_\star-k_{\rm ff} B^{3/2},\nonumber\\
 k_{\rm ff}&=\frac{\epsilon_{\rm ff}}{t_{\rm ff}(C)\sqrt C},\qquad B(s)=C .
 \label{eq:joint}
\end{align}
We divert any excess at $C=10^4\,\Ms$. A negative right side at $B=0$ ends the supply. The initial stock is attainable within this model even if star formation begins at $u=0$. For $\zeta\ge0.98$ and $0\le\epsilon_{\rm ff}\le0.01$, the supply before the draw is at least $0.98\times69{,}755\,\Ms\,{\rm Myr}^{-1}$. The largest loss rate is $0.01 C/t_{\rm ff}(C)$. The reservoir fills within 0.204 Myr and can remain full until any of the starts considered below.

\begin{figure*}[!tp]\centering
\includegraphics[width=0.965\textwidth,height=.67\textheight,keepaspectratio]{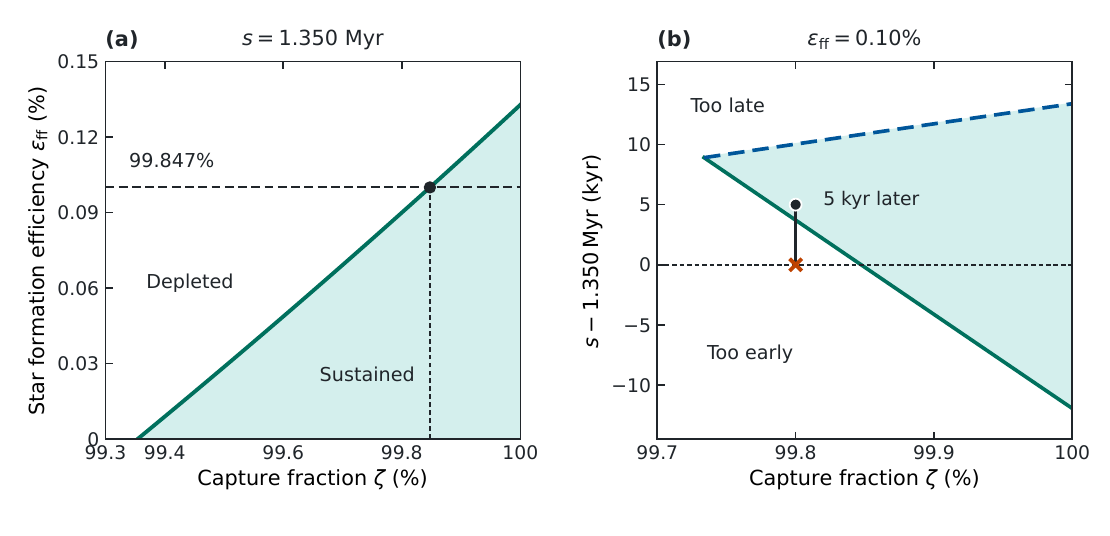}
\caption{Conditions for a continuous 1.65 Myr draw from the rising shell. Shading marks the allowed region for $C=10^4\,\Ms$ with no returns or linear leakage. (a) At $s=1.350$ Myr the dot gives the minimum capture fraction for $\epsilon_{\rm ff}=0.10\%$. (b) At this efficiency the solid and dashed curves give the earliest and latest starts. At 99.8\% capture, shifting the start from the cross to the dot postpones the draw by 5 kyr. Gas stored at shutoff then supplies the last 5 kyr. The vertical axis gives the shift in the start of accretion. The shell arrival times stay fixed.}\label{fig:joint}\end{figure*}

\subsubsection{A fixed start}

First let $s=L-D=1.35$ Myr. The rising rate $q_\zeta$ crosses $m_\star$ once at $u_{\rm eq}(\zeta)$. Before that crossing the stock decreases. Between the crossing and shutoff, $\dot B$ at $B=0$ is nonnegative. The limiting trajectory therefore touches zero at $u_{\rm eq}$. Integrating Equation~(\ref{eq:joint}) along this trajectory gives
\begin{align}
 C &=\int_s^{u_{\rm eq}} [m_\star-q_\zeta(u)]\,du \nonumber\\
   &\quad + k_{\rm ff}\int_s^{u_{\rm eq}} B(u)^{3/2}\,du .
 \label{eq:touch}
\end{align}
The first term measures the shortfall in captured gas. The second gives the mass converted into other stars by that time. Lower capture also reduces the second term by depleting the gas sooner. Adding the losses from two separate runs would miss this dependence.

Figure~\ref{fig:reserve} varies each loss separately. At $\epsilon_{\rm ff}=0$ the minimum capture fraction is 99.354\%. At $\zeta=1$ the limiting efficiency is 0.0013284. Raising the efficiency to 1\% empties the reservoir 0.603 Myr after the draw begins. With linear leakage alone at full capture, Equation~(\ref{eq:leak}) instead requires $t_{\rm loss}\ge5.36$ Myr.

At $\epsilon_{\rm ff}=0.001$ the critical capture fraction rises to 99.847\% (Figure~\ref{fig:joint}a). At the crossing, $u_{\rm eq}=2.60666$ Myr, the two terms in Equation~(\ref{eq:touch}) are $9415.52$ and $584.48\,\Ms$. With 99.8\% capture, the reservoir runs dry after 1.168 Myr. With 99.9\% capture it retains at least $57.8\,\Ms$ throughout the draw. The precision of the threshold describes the numerical solution at fixed inputs.

\subsubsection{Varying the start}

We now hold the arrival history fixed and allow the star to continue drawing gas after the shell ends. A later start avoids part of the early deficit but lengthens the interval that must be supplied entirely from storage. For a given $\zeta$ and $\epsilon_{\rm ff}$ we integrate Equation~(\ref{eq:joint}) backward from zero stock at $u_{\rm eq}$ to $B=C$. This gives the earliest start $s_{\min}$ that avoids a shortage before the crossing. Let $B_s(L)$ be the stock at shutoff for a draw still in progress. To finish the draw we also require
\begin{align}
 s+D-L&\le \tau_{\rm drain}[B_s(L)],\nonumber\\
 \tau_{\rm drain}(b)&=\int_0^b\frac{dB}{m_\star+k_{\rm ff} B^{3/2}} .
 \label{eq:drain}
\end{align}
For a draw ending by $L$ only the early test is needed. For a draw extending beyond $L$, equality in Equation~(\ref{eq:drain}) gives the latest start $s_{\max}$ if a feasible interval exists (Appendix~\ref{app:joint}).

At $\epsilon_{\rm ff}=0.001$ and $\zeta=0.998$, accretion can begin between 1.35371 and 1.36004 Myr after the first direct arrival (Figure~\ref{fig:joint}b). For $s=1.355$ Myr the stock falls to $18.1\,\Ms$, recovers to $934.8\,\Ms$ at shutoff and ends at $434.7\,\Ms$. Allowing $s$ to vary lowers the minimum capture fraction to 0.997338 at $s=1.35891$ Myr. We prescribe the start in these tests.

A simulation would need to record capture, losses and the onset of accretion for the same star. At $\zeta=0.998$ the allowed interval spans only 6.32 kyr. Output every 10 kyr could miss it. Shortening the sampling interval would test convergence of the minimum stock and the longest interruption.

\section{Conclusions}\label{sec:conclusions}

For lossless storage, Equation~(\ref{eq:store}) gives two conditions for continuous accretion. The captured mass must cover the cumulative draw at every time, and the reservoir must be large enough to cover the greatest cumulative shortfall over any subinterval. Both conditions concern gas available to this star at 0.1 pc.

For $s=1.35$ Myr, $900{,}000\,\Ms$ entering in 3 Myr requires a reserve of $21{,}253\,\Ms$ for a constant pulse and $9{,}239\,\Ms$ for a rising shell flux. The comparison assumes slow contraction, full capture, no return and free diversion of surplus gas. With a capacity of $10^4\,\Ms$, delaying only the gas due from the start of accretion onward by 7.61 kyr uses up the shell's margin. If the star begins accreting later, the rising flux reduces the early deficit. The reserve must then last longer after the shell runs out. The balance between these effects limits the range of starting times when other stars also consume the gas.

A planar shock preserves both tangential velocity components. The reduction in normal velocity dispersion alone cannot establish capture. In both fixed dark potentials the warm cloud contracts and rebounds when cooling is turned off. With atomic cooling it reaches 8.21 pc on the first pass only in the more concentrated trial profile. Molecular cooling brings it to that radius in both potentials and lowers the Jeans mass early in the contraction. At fixed interception efficiency per free-fall time in the trial potential, the direct fraction rises from 29\% along the prescribed slow path to 80\% under the virial acceleration. The faster contraction gives fragments less time to intercept gas. How much of the remaining gas the star captures depends on how it loses its kinetic energy.

At the same imposed inlet flux the direct arrivals span 4.32 Myr for the expanding trial core and 2.87 Myr for the initially isolated ground state. The trial core expands even without the gas potential. With the common inlet and $\mu=0.75$, the ground state requires more return than the trial profile when storage is forbidden and less when the capacity is $10^4\,\Ms$. Initial equilibrium, the gravity assigned to the incoming gas and the storage prescription all affect this comparison.

In the early-start model of Table~\ref{tab:stars}, the selected return streams suffice if 20\% of the intercepted gas forms stars locally. At 30\% the reservoir runs dry, although a further $200\,\Ms$ returned uniformly during accretion would change the outcome. The result depends on which fragments survive, how they are supported and when they release their gas.

We prescribe a 1 Myr transit from 8.21 to 0.1 pc for direct gas and a torque law for migrating clumps. Predicting accretion onto one star requires resolving this transport, losses to neighboring stars and the flow to the stellar surface. The $10^5\,\Ms$ black hole in the growth estimate remains an assumed initial mass.

\section*{Data and code availability}
Running \texttt{python3 rebuild.py --from-data} uses the stored cloud and wave histories to reproduce the English manuscript and figures. The archive includes the forward and backward integrations. The code uses NumPy, SciPy and Matplotlib \citep{numpy,scipy,mpl}.

\section*{Use of AI tools}
The author used ChatGPT (OpenAI, including Codex) to search the literature, derive equations, develop code, check numerical results and draft and revise the manuscript and figure captions. The author takes responsibility for the methods, results and interpretation.

\clearpage
\appendix
\renewcommand{\theHequation}{app.\Alph{section}.\arabic{equation}}

\section{Bounds on fragment survival and gas supply}\label{app:fates}

\subsection{Tidal volume and fluid equilibrium}

The tidal lobe reaches its largest volume when vertical compression vanishes. For $q_t=0$ and directions uniform in solid angle, $|n_X|=\sqrt{(3z-2)/z^3}$ is uniform on $[0,1]$. Integrating by parts gives
\begin{equation}
 V(0)=1-3\int_{2/3}^1\sqrt{z(3z-2)}\,dz
 =\frac{\mathrm{arcosh}\,2}{2\sqrt3}.
\end{equation}
Increasing the central point mass shrinks the lobe. At a fixed displacement $(X,Y,Z)$ inside $r_J$, subtract the effective potential at the saddle from its value at the displaced point. The derivative of this difference with respect to $M_c$ is $G(3r_J^2-3X^2+Z^2)/(2r_b^3)\ge0$. We use this monotonicity to solve for $M_{\rm lim}$ by bisection.

For a uniform fluid ellipsoid at rest in the rotating frame, assume isotropic pressure and constant pressure over the surface. Align the semiaxes with the coordinate axes, take their lengths proportional to $l_i=(1,b,c)_i$, and let $a$ be the radius of a sphere of equal volume. The interior gravitational acceleration has components $-2\pi G\rho A_i x_i$, where
\begin{equation}
 A_i=bc\int_0^\infty
 \frac{dv}{(l_i^2+v)\sqrt{\prod_j(l_j^2+v)}} .
\end{equation}
Differentiating $[\prod_j(l_j^2+v)]^{-1/2}$ and integrating over the same range gives $\sum_i A_i=2$. The effective potential must be equal at the tips of the three axes, so
\begin{align}
 \lambda_e&=\frac{\mathcal T}{2\pi G\rho}=\tfrac23(a/r_J)^3=A_1-b^2 A_2,\nonumber\\
 b^2 A_2&=c^2(A_3+q_t\lambda_e).
\end{align}
The integrals for $l_i^2 A_i$ have the same ordering as the semiaxes $l_i$, which implies $1>b\ge c$. Raising $c$ to $b$ increases the difference in the first equation through the factor $c/\sqrt{c^2+v}$. With $y=1-b^2$ and $t=1/(1+v)$, the integral and its truncated series give
\begin{align}
 \lambda_e&\le y(1-y)\int_0^1\frac{\sqrt t(1-t)}{(1-yt)^2}\,dt\nonumber\\
 &\le\sum_{n=0}^{32}(d_n-d_{n-1})y^{n+1},\quad
 d_n=\frac{4(n+1)}{(2n+3)(2n+5)} .
\end{align}
We set $d_{-1}=0$. Every coefficient after the first is negative, so truncation gives an upper bound. The polynomial is concave on the unit interval and lies below its tangent at $y=147519/200000$. The larger of the two endpoint values of the tangent, multiplied by $3/2$, is less than 0.211.

\subsection{Orbital power and radiative cooling}

Eliminating $c_s$ via the Jeans mass gives $5ac_s^2/(Gm)=15/(\pi^2\delta^{1/3})$. Within the birth orbit of each Inner candidate, the soliton mass is less than 3\% of the enclosed cusp mass. The slope then satisfies $\partial\ln M/\partial\ln r<5/3$, so the available power increases as the orbit shrinks. Growth of the central mass also increases the available power. At fixed temperature, depletion reduces the required power $g\mathcal D$ per unit initial mass. The power requirement is hardest to meet at birth.

For the volume criterion, the tidal limit gives the independent bound $3M\le\delta M_g\xi^3 V(0)+\xi M_g+4\pi\rho_s(0)r_b^3$. All samples on these grids have $r_b<3.24$ pc and $m>845\,\Ms$. These inequalities give $M<105{,}378\,\Ms$ and $\mathcal D/(\Omega|\dot j|)>1.007$ without solving for the individual values of $M_{\rm lim}$.

In the local thermalization model, newly formed stars take a share of the thermal and random kinetic energies in proportion to their mass and remain mixed with the gas. Depletion lowers the gas density without volume work. We set $n_b=\delta\nh(b)$ and evaluate the specific cooling rate $\ell=\mathcal L/\rho_{\rm gas}$ at the current hydrogen nucleus density $g n_b$. With $H$ the driving power per unit remaining gas mass, we impose
\begin{align}
 \tfrac32\,d c_s^2/dt&=\mathcal D-\ell,\nonumber\\
 \tfrac32\,d\sigma^2/dt&=H-\mathcal D,\qquad H=\ell .
\end{align}
We evaluate $\mathcal D$ at the current velocity dispersion. Over the sampled range, cooling increases with both temperature and density. As the density falls, the temperature at which $\ell=\mathcal D$ rises. The gas starts below this temperature and cannot cross it because the heating and cooling rates balance there. Hence $\ell\le\mathcal D$.

We bound $\ell$ by the sum $\ell^+(T)$ of the molecular rate in local thermodynamic equilibrium and the atomic rate at $n_b$. Define the crossing by $\ell^+(T_+)=\mathcal D(T_+)$. Below $T_+$ the increasing function $\ell^+$ bounds the cooling rate, and above it the decreasing function $\mathcal D$ does so. Thus $g\ell\le\mathcal D(T_+)$ throughout. We retain the original weight of each stream whose available power at birth meets this upper bound and assign zero return to all others. This test gives a sufficient condition under the adopted cooling law. The optical depth, chemical abundances, and contributions from other cooling channels remain uncertain.

\subsection{Capacity bounds for binned returns and a compact reservoir}

Let $k=m_\star-\zeta P>0$ be the deficit in direct supply. For bins of width $d$, define $Q_i$ at boundary $i$ by subtracting the captured returns accumulated since the start of the draw from $k\,i d$. Let $\Delta Q_{i:j}$ be the largest increase between any two time-ordered boundaries from $i$ through $j$, allowing zero. For an initially full, passive reservoir without leakage, Equation~(\ref{eq:store}) gives
\begin{equation}
 \Delta Q_{0:n}\le C_{\rm req}\le 2kd+\Delta Q_{1:n-1}.
\end{equation}
The two partial bins at the ends of a shortage can each add at most $kd$ to the deficit accumulated over whole bins.

For a leaking reservoir, define $Y_d=kt_{\rm loss}[\exp(d/t_{\rm loss})-1]$ and work backward from zero required stock at shutdown. Suppose the bin receives a captured return mass $r$ and must end with stock $b$. If the entire return arrives at the start of the bin, the reservoir must hold $J_d=Y_d+b\exp(d/t_{\rm loss})$ immediately after the deposit. An initial stock of $\max[Y_d,J_d-r]$ suffices for any timing within the bin. The first term covers a deposit at the end. We check $C\ge J_d$ at each step and verify that the prefill supplies the required initial stock. Both bounds assume the integrated return mass in each bin is known.

For a compact reservoir, we add the stored mass $B_s(w)=B(s+w)$ to the stellar point mass. We assume no leakage or diversion below capacity and derive a necessary condition for uninterrupted feeding. Write $P_c=\zeta P$ and $M_0=10\,\Ms$, with time measured from the start of the draw. Since $P_c s>C$, the reservoir starts full, $B_s(0)=C$. Set $(t_0,b_0)=(0,C)$. Given lower bounds $B_s(t_j)\ge b_j$ at successive checkpoints, the central mass satisfies
\begin{equation}
 M_-(w)=M_0+\max\{m_\star w,P_c w+
 \max_{t_j\le w}(b_j+kt_j)\}\le M_c .
\end{equation}
The bound uses $\dot M_c\ge P_c$, which holds even during overflow. Before the draw we use $M_-=M_0+\min(C,P_c[w+s]_+)$.

For each sample, set $\alpha=(M_g-m)/R$ and $Z=1/j$. At fixed $Z$, dropping the nonnegative dark mass gives a lower bound on $1/r$ and hence
\begin{align}
 \dot Z&\ge f(Z,w)=\epsilon_j\left[h+\sqrt{h^2+G\alpha Z^2}\right]^2,\nonumber\\
 h&=GM_-(w)Z^2/2 .
\end{align}
Arrival after $t$ requires $Z(t)\le[G r_a(M_-(t)+\alpha r_a)]^{-1/2}$ for an aperture of radius $r_a=0.1$ pc. Given an upper bound $U$ at $w+d$, monotonicity gives the bound $U-d f([U-d f(U,w)]_+,w)$ at the preceding step. We step backward until this bound falls below the smallest birth value of $Z$ possible by $w$. To compute that minimum, we use $M_c\le\min(M_{\rm lim},M_0+m_\star[w]_++C)$ and zero stock before $-s$. Earlier births cannot supply gas after the checkpoint.

The latest possible birth must satisfy both $M_-\le M_{\rm lim}$ and $w\le b+L-t_p-s$. Allowing full gas release from every birth in the remaining time span $\Delta w_i$ for each sample gives
\begin{equation}
 B_s(t)\ge k(D-t)-\frac{\zeta(1-p_{\rm ref})S}{N}\sum_i\Delta w_i .
\end{equation}
We reduce each calculated lower bound by $0.01\,\Ms$ to allow for numerical error. We update the bounds at 0.85, 0.88, 0.91, 0.93, 0.94, 0.95, and 0.955 Myr. With $N=5120$ and time steps of 62.5 yr, at most $114.00\,\Ms$ of returned gas can be captured after the last checkpoint. The direct supply falls short by $10{,}163\,\Ms$ over that interval. The exclusion applies only at the tested capacity because changing $C$ also changes the potential.

\section{Numerical methods and checks}\label{app:checks}
\setcounter{equation}{0}

\subsection{Cooling rates and direct gas fractions}

We use cgs units with temperature $T$ in K. Define $T_3=T/1000$, $v=\log_{10}T$, $n_e=x_e\nh$, $n_2=\xmol\nh$, and $n_1=(1-x_e-2\xmol)\nh$. The cloud and its fragments share the cooling function
\begin{align}
 \mathcal L&=n_e n_1\,\frac{7.5\times10^{-19}\exp(-118348/T)}{1+\sqrt{T/10^5}}
 +n_2\frac{n_1\Lambda_0\Lambda_{\rm LTE}}{n_1\Lambda_0+\Lambda_{\rm LTE}},\nonumber\\
 \log_{10}\Lambda_0&=-103+97.59v-48.05v^2+10.80v^3-0.9032v^4,\nonumber\\
 \Lambda_{\rm LTE}&=\frac{9.5\times10^{-22}T_3^{3.76}}{1+0.12T_3^{2.1}}e^{-(0.13/T_3)^3}
 +3\times10^{-24}e^{-0.51/T_3}+6.7\times10^{-19}e^{-5.86/T_3}
 +1.6\times10^{-18}e^{-11.7/T_3}.
 \label{eq:coolrate}
\end{align}
The fit gives $\Lambda_0$ in $\mathrm{erg\,cm^3\,s^{-1}}$, so $n_1\Lambda_0$ and $\Lambda_{\rm LTE}$ both give power per molecule. We assume optically thin emission and use the low-density fit of \citet[][Equations~A5--A7]{gp} between 10 and $10^4$ K. The fit assumes an ortho-to-para ratio of 3. Its authors note that proton exchange dominates spin conversion at $\mathrm{H}^+/\mathrm{H}\gtrsim10^{-4}$, a range that includes our adopted ionization fraction. We do not evolve that ratio.

The atomic excitation rate and the LTE coefficients follow \citet[][Equations~11--14]{cool}. For the molecular interpolation we use the neutral collider density $n_1$ in the denominator $n_1\Lambda_0+\Lambda_{\rm LTE}$. Using $\nh$ there instead, with the same numerator, changes the rate by less than $0.221\%$ at the adopted molecular abundance. This bound applies only to the density used for interpolation. We omit the molecular term for atomic gas and both line cooling terms in the adiabatic control. The thermal energy per particle remains $3k_BT/2$ even with the small molecular fraction.

We integrate the prescribed trajectory in $y$ with an implicit Radau method. We interpolate among 7040 output samples to locate the cooling transitions in Figure~\ref{fig:thermal} and retain the 1760-sample reference fraction for the supply calculation. With molecular cooling, 880, 1760, and 3520 samples give direct fractions of 0.290407, 0.290398, and 0.290396, respectively. The larger error on the coarse grid arises at the early Jeans crossing. Varying $p$ while holding $f_0$ fixed can shift a marginal supply history across the target. We calculate $f_0$ with the value of $p$ used for the pulse.

\subsection{Shell arrival times and cloud contraction}

In the uniform shell, the mass coordinate fixes the initial radius through $R_i^3=R_{\rm in}^3+(R_{\rm out}^3-R_{\rm in}^3)m/M_{\rm sh}$. We substitute $r=R_i-(R_i-r_c)z^2$ in Equation~(\ref{eq:shell}), differentiate under the integral, and interpolate cumulative mass as a function of arrival time with cubic Hermite polynomials. Increasing the number of mass intervals from 512 to 1024 and the quadrature order from 32 to 48 changes each reserve in Figure~\ref{fig:shell} by less than $0.01\,\Ms$. We also integrate the orbits directly to check arrival times and their derivatives.

For free motion under Equation~(\ref{eq:virialclosure}), we integrate the radius, edge speed, and temperature together, accumulate the radiated energy, and integrate $dt/t_{\rm ff,g}$ between Jeans crossings. For the trial profile, stopping times from DOP853 differ by less than $10^{-5}$ Myr from those of an independent implicit integration with $TR^2$ as the thermal variable. The absolute residual after adding radiative losses to the change in specific energy is below $10^{-5}\,({\rm km\,s^{-1}})^2$. Without radiation, energy conservation also gives the turning radius directly.

For the fixed ground state in Figure~\ref{fig:virial}b, the computational domain spans 2048 pc at 0.125 pc spacing. Solving the radial Schr\"odinger--Poisson boundary value problem separately by collocation changes the stopping times by less than $2\times10^{-5}$ Myr. The calculation assumes the cloud remains uniform throughout. These numerical checks cannot verify that assumption.

\subsection{Tidal disruption and gas arrival rates}

We integrate over one octant in Equation~(\ref{eq:fragvol}) by Gauss--Legendre quadrature in $|n_Z|$ and azimuth. The substitutions $\kappa=n_X^2-q_t n_Z^2$ and $v=1/z-1/2$ reduce the cubic to $4v^3-3v=1-2\kappa$. For $\kappa\ge0$ the required root is $v=\cos[\arccos(1-2\kappa)/3]$. For negative $\kappa$ we replace the trigonometric functions with $\cosh$ and $\operatorname{arcosh}$. We check the surface by direct root finding.

In Figure~\ref{fig:lobe}b we increase the number of birth samples from 1280 to 2560, the radial grid count from 800 to 1600, and the angular quadrature order from 16 to 32 simultaneously. The largest change in $W$ across the scan is 0.00263 Myr. This difference measures sensitivity to grid resolution within the assumed disruption model.

In a fixed host, $t_i$ is the sum of the time from entry to fragment birth, the drift time to stripping, and the subsequent gas travel time. For $u\ge0$, the capture rate in Table~\ref{tab:lobe} is
\begin{equation}
 \dot A(u)=\zeta\left[p_{\rm ref} S_L(u)+
 \frac{1-p_{\rm ref}}{N}\sum_{i\ {\rm released}}g_i S_L(u+t_p-t_i)\right].
 \label{eq:fixedflux}
\end{equation}
The denominator counts every sample, even those whose fates remain unresolved. The sum can be empty. We sort the start and end times of all contributions and determine $W$ from the constant rates between successive changes. A stricter birth criterion can remove streams from the sum. Stricter containment during migration can instead advance the release time. The two changes can shift $W$ in opposite directions.

In a growing host, the arrival time depends on when the gas enters. For each arrival bin we integrate the surviving fraction over the entry intervals that supply it. In the early radial case with orbital driving, halving the bin width from 5 to 2.5 kyr at fixed orbital resolution changes the returned mass from $94{,}048$ to $94{,}047\,\Ms$. The total mass alone cannot locate the final shortage. We give bounds in Table~\ref{tab:power} and separately check the final interval without returns.

\subsection{Wave evolution and gas transport}

Both wave grids span 1024 pc. The coarse grid uses 0.50 pc radial spacing, a time step of 0.002 Myr, and 151 entry times. For both initial profiles with a contracting reference cloud at $\mu=0$, the maximum norm error on the finer grid is below $5\times10^{-12}$. Norm conservation checks the wave integrator.

To check gas transport, we reconstruct the flux by interpolating the recorded trajectories and integrating the return kernel over each time interval. For all six histories in Table~\ref{tab:wave}, the reconstructed yields differ from the original values by at most 0.001 percentage points. Both calculations use the same wave solution, so this comparison cannot test the assumed source of the gravitational potential.
\subsection{Limits on the start of accretion}\label{app:joint}

For the shell in Section~\ref{sec:two}, any start after $L-D+C/m_\star=1.45$ Myr fails even if the reservoir is full at shutoff. All earlier candidate starts precede $u_{\rm eq}$. Solutions of Equation~(\ref{eq:joint}) preserve their ordering in initial mass. A full reservoir at a later start therefore reaches the crossing with at least as much gas as at an earlier viable start. Before $s_{\min}$ even the full stock is insufficient. A draw ending before the crossing would also fail if it started earlier than $s_{\min}$, since $q_\zeta$ is increasing and the later draw starting at $s_{\min}$ already touches zero within $D$.

For the late limit, compare two draws starting $\delta$ apart, both extending to shutoff. While the earlier draw runs alone it loses less than $m_\star\delta$ from storage because $q_\zeta>k_{\rm ff} C^{3/2}$. After the second draw starts, the larger stock has the larger sink. Diversion at capacity can only decrease the difference. The later draw thus gains less than $m_\star\delta$ at $L$. Since $d\tau_{\rm drain}/db\le1/m_\star$, its extra stock lasts less than $\delta$. The time required after shutoff increases by $\delta$, so the margin decreases strictly. At the lowest feasible capture fraction the two limits on $s$ coincide. Higher capture increases the stock at any given time up to overflow.

We interpolated the tabulated shell rates with a monotone cubic and integrated to the rate crossing. For the fixed start we also integrated backward using a quadratic on each shell interval that matches both endpoint rates and the interval mass. At $\epsilon_{\rm ff}=0.001$ the two critical capture fractions agree within $10^{-8}$. Reducing the maximum time step from 10 to 2.5 kyr changes either endpoint at $\zeta=0.998$ by less than $10^{-6}$ Myr. We integrate separately across the discontinuity at $L$. We also integrated forward to $L$ and backward from the end of the draw through the interval without supply. Matching the two stocks at $L$ recovers both limits in Figure~\ref{fig:joint}b when combined with the early test. For $s=1.355$ Myr and $\zeta=0.998$, the initial $10{,}000\,\Ms$ plus $156{,}025.96\,\Ms$ captured during the draw accounts for $165{,}000\,\Ms$ accreted, $591.30\,\Ms$ converted into other stars and $434.66\,\Ms$ left in storage. These comparisons hold the input shell and capture law fixed.

\section{Transmission of velocity fluctuations at an accretion shock}\label{app:shock}
\setcounter{equation}{0}
\subsection{The shell and cloud shocks}

We take inward velocities as positive. The shell overtakes a cloud moving at $V=8.83$ km s$^{-1}$ with hydrogen density $\nh=21.1\,{\rm cm^{-3}}$. The shell speed $U$ and density at the two ends of the pulse are $(U,\nh)=(51,2.60)$ and $(57,3.50)$ after rounding, in km s$^{-1}$ and cm$^{-3}$. We also calculate an intermediate case, $(54,3.05)$. The pressureless trajectory in Equation~(\ref{eq:shell}) leaves the thermodynamic state unspecified. We assign both streams the initial temperature and composition of the molecular cloud in Section~\ref{sec:thermal}. We neglect magnetic fields, transport along the front and the gravitational acceleration during passage through the thin shock.

On the shell and cloud sides, $i={\rm s,c}$, let $P_i$ and $\rho_i$ be the upstream pressure and density. In the two-shock branch of the local Riemann problem, the change in normal speed $F_i$ depends on the downstream pressure $P$. Conservation of mass, momentum and energy gives

\begin{align}
 F_i(P)&=(P-P_i)\left[\frac{2}{\rho_i[(\gamma+1)P+(\gamma-1)P_i]}\right]^{1/2},\nonumber\\
 F_{\rm s}(P_*)+F_{\rm c}(P_*)&=U-V,\qquad
 u_*=U-F_{\rm s}(P_*)=V+F_{\rm c}(P_*).
 \label{eq:pair}
\end{align}
For $\gamma=5/3$ we obtain $P_*>\max(P_{\rm s},P_{\rm c})$. The two downstream states share a pressure and a normal velocity at the contact. The tangential velocity is continuous through each shock and may jump at the contact. The shell enters its shock at 46.47--49.61 km s$^{-1}$ in the shock frame, corresponding to Mach 5.00--5.34. The compression ratio $\chi_{\rm s}=\rho_{*,{\rm s}}/\rho_{\rm s}$ ranges from 3.57 to 3.62. We checked the solution independently by varying $u_*$ until the two downstream pressures agreed.

Differentiating the pressure matching condition at fixed upstream thermodynamic states gives

\begin{equation}
 \delta u_*=\mathcal A_{\rm s}\,\delta U+(1-\mathcal A_{\rm s})\,\delta V,\qquad
 \mathcal A_{\rm s}=\frac{F'_{\rm c}}{F'_{\rm s}+F'_{\rm c}} .
 \label{eq:jac}
\end{equation}
Both derivatives, evaluated at $P_*$, are positive. Hence $0<\mathcal A_{\rm s}<1$. At fixed $V$ the downstream difference between any two normal speeds is smaller than their incident difference, even for finite perturbations if every intermediate speed lies on the same branch. The mass-weighted variance falls because it equals half the mean squared difference between independent draws from the mass-weighted velocity distribution. For the isothermal calculation at 8000 K, mass and momentum conservation give the same functions with $\gamma=1$. The ideal gas jump gives $\mathcal A_{\rm s}=0.300$--0.318 and the isothermal jump gives 0.311--0.324.

On each side of the shell shock, $k$ denotes the mass-weighted mean kinetic energy per unit mass relative to the local mean velocity. With a fixed normal and a smooth cloud, weak isotropic fluctuations of dispersion $\sigma$ per component enter with $k_1=3\sigma^2/2$. Two tangential components pass unchanged, giving $k_2/k_1=(2+\mathcal A_{\rm s}^2)/3$.

If the upstream densities fluctuate at fixed temperatures, the right side of Equation~(\ref{eq:jac}) acquires a term $\mathcal B\,\delta\ln(\rho_{\rm s}/\rho_{\rm c})$. For the intermediate ideal gas case, $\mathcal B=5.73$ km s$^{-1}$. The downstream variance then depends on the covariances of the two incident speeds and the log density ratio.

\subsection{Dispersion from changes in shock orientation}

We project both incident velocities onto a unit normal $\mathbf n$ and solve Equation~(\ref{eq:pair}) for each orientation. The shell velocity after crossing is $\mathbf v_2=\mathbf v_1+(u_*-\mathbf v_1\cdot\mathbf n)\mathbf n$. Independent increments $\pm\sigma$ in each Cartesian component give eight incident velocities. For each velocity the normal tilts by $\pm\theta$ in a single plane, independently of the increments. The 16 local states have equal mass. With $\bar{\mathbf v}_{\mathbf n}$ the mean velocity for a given normal and $\bar{\mathbf v}$ the overall mean, both weighted by mass, the downstream variance gives

\begin{equation}
 k_2=k_{\rm w}+k_{\rm b}
 =\tfrac12\langle|\mathbf v_2-\bar{\mathbf v}_{\mathbf n}|^2\rangle_m
 +\tfrac12\langle|\bar{\mathbf v}_{\mathbf n}-\bar{\mathbf v}|^2\rangle_m .
 \label{eq:orient}
\end{equation}
In the intermediate shell case with $\sigma=2$ km s$^{-1}$, the ratio $k_2/k_1$ rises from 0.699 at $0^\circ$ to 0.972 at $3^\circ$ and 1.454 at $5^\circ$. At $5^\circ$, dispersion within groups contributes 0.699 in units of $k_1$ and the difference between means contributes 0.755. The change in flow direction alone accounts for the excess without a turbulent cascade.

Expanding in the velocity perturbations and the tilt in radians gives, to the lowest nonzero order,
\[
 2(k_2-k_1)\simeq-(1-\mathcal A_{\rm s}^2)\sigma^2
                   +(U-u_*)^2\theta^2 .
\]
The mixed term vanishes because the tilt and incident tangential velocity are independent. This expansion gives equal incident and transmitted energies at $3.14^\circ$. The finite-amplitude calculation gives $3.15^\circ$. Both the incident dispersion and the choice of a common mean enter this angle.

\subsection{An exact solution for correlated density and velocity perturbations}

A wave with correlated density and velocity perturbations admits a stationary planar shock at $x=0$. For the unperturbed normal shock in an ideal gas, denote the speeds, densities and pressures by $U_i$, $\rho_{i0}$ and $P_i$, with 1 upstream and 2 downstream. Define $r_1=1$ and $r_2=r=U_1/U_2$. The incident wave vector makes an angle $\psi$ with the normal. With $C_\psi=\cos\psi$, $S_\psi=\sin\psi$, wavenumber $\kappa$ and $|\epsilon S_\psi|<1$, the fields are

\begin{align}
 f_i&=\cos[\kappa(r_i C_\psi x+S_\psi y-U_1 C_\psi t)],\qquad
 h_i=1+\epsilon S_\psi f_i,\nonumber\\
 u_i&=U_i h_i,\qquad v_i=-\epsilon U_1 C_\psi f_i,\qquad
 \rho_i=\rho_{i0}h_i^{-2},\qquad p_i=P_i .
 \label{eq:shmode}
\end{align}
The identity $r_iU_i=U_1$ implies that the phase moves with the gas and that the velocity field has zero divergence. The fields satisfy the Euler equations at constant pressure on either side. At the front $h_1=h_2$, so the mass flux on both sides changes by the same factor $h_1^{-1}$. The normal momentum flux retains its unperturbed value and the tangential velocity remains continuous. The specific enthalpy and normal kinetic energy both scale as $h_1^2$, preserving the energy jump condition at every phase.

At equal phase the upstream and downstream mass weights are proportional. Subtracting each side's mean velocity gives the energy ratio. Taking the curl gives the corresponding ratio of vorticity amplitudes $|\omega|_{\rm amp}$,

\begin{equation}
 \frac{k_2}{k_1}=C_\psi^2+\frac{S_\psi^2}{r^2},\qquad
 \frac{|\omega_2|_{\rm amp}}{|\omega_1|_{\rm amp}}
 =r C_\psi^2+\frac{S_\psi^2}{r}.
 \label{eq:modegain}
\end{equation}
At Mach 3 with $\gamma=5/3$ and $\psi=30^\circ$, the compression ratio is $r=3$. The transmitted wave carries $7/9$ of the incident fluctuation energy per unit mass. Its vorticity amplitude increases by a factor of $7/3$ because compression shortens the normal wavelength and steepens the velocity gradient. We checked all four fluxes at 4096 phases for $\epsilon=0.2$. The incoming density variation compensates the change in normal speed and keeps the shock planar. These ratios apply to that wave. Transmission of a turbulent spectrum would require a specification of the other incident modes and their correlations.

\end{document}